\documentclass[sigconf,nonacm]{acmart}
\AtBeginDocument{%
  }

\usepackage{verbatim} %comments
\usepackage{float}
\usepackage{algorithm}

\usepackage{array}
\usepackage{textcomp}
\usepackage{url}
\usepackage{graphicx}

\usepackage{tikz}
\usepackage{orcidlink}

\usepackage{nicefrac}       % compact symbols for 1/2, etc.
\usepackage{microtype}      % microtypography
\usepackage{xcolor}         % colors
\usepackage{placeins}
\usepackage{standalone}
\usepackage{xspace} 
\usepackage{enumitem}
\usepackage{booktabs, makecell} % for professional tables
\usepackage{threeparttable}
\usepackage{mathtools}
\usepackage[noend]{algorithmic}
\usepackage{pifont}
\usepackage{multirow}

\usepackage{keytheorems}

\newcommand{\PROC}{\item[\textbf{Procedure}]}

\newcommand{\Z}{\mathbb{Z}\xspace}

\newcommand{\R}{\mathbb{R}\xspace}

\newcommand{\sI}{\mathbb{I}\xspace}

\newcommand{\CKKS}{CKKS\xspace}

\newcommand{\Rot}{\textsf{Rot}\xspace}

\newcommand{\Rankvec}{\textsf{RankVec}\xspace}
\newcommand{\Rankselect}{\textsf{RankSelect}\xspace}
\newcommand{\Privtopk}{\textsf{PrivTopk}\xspace}

\newcommand{\Blocktopk}{\textsf{BlockTopk}\xspace}
\newcommand{\BlocktopkS}{\textsf{BlockTopk}_S\xspace}
\newcommand{\BlocktopkM}{\textsf{BlockTopk}_M\xspace}

\newcommand{\Merge}{\textsf{Merge}\xspace}

\newcommand{\tn}{\tilde{n}\xspace}

\newcommand{\rotsum}{\textsf{RotSum}\xspace}

\newcommand{\rowsum}{\textsf{RowSum}\xspace}
\newcommand{\colsum}{\textsf{ColSum}\xspace}
\newcommand{\copyr}{\textsf{RowCopy}\xspace}
\newcommand{\copyc}{\textsf{ColCopy}\xspace}
\newcommand{\rowtrans}{\textsf{RowTrans}\xspace}
\newcommand{\coltrans}{\textsf{ColTrans}\xspace}

\newcommand{\Add}{\textsf{Add}\xspace}
\newcommand{\Mult}{\textsf{Mult}\xspace}

\newcommand{\ct}{\Vec{ct}\xspace}

\newcommand{\CT}{\Vec{C}\xspace}
\newcommand{\rc}{\Vec{ct}_{\text{rc}}\xspace}

\newcommand{\cc}{\Vec{ct}_{\text{cc}}\xspace}

\newcommand{\res}{\Vec{ct}_{\text{out}}\xspace}

\newcommand{\Eqtest}{\textsf{eqtest}\xspace}

\newcommand{\sign}{\textsf{sign}\xspace}

\newcommand{\ESF}{\textsf{ESF}\xspace}

\newcommand{\knn}{$k$-NN\xspace}

\newcommand{\EIF}{\textsf{EEF}\xspace}

\newcommand{\floor}[1]{\lfloor #1 \rfloor}
\newcommand{\ceil}[1]{\lceil {#1} \rceil}

\newcommand{\plain}[1]{\Bar{#1}}

\newcommand{\colmask}{\plain{c}\xspace}
\newcommand{\rowmask}{\plain{r}\xspace}
\newcommand{\skewmask}{\plain{s}\xspace}
\newcommand{\rankvec}{\Vec{ct}_{\text{rk}}\xspace}

\newcommand{\cm}{\Vec{ct}_{B}\xspace}

\newcommand{\targetvec}{\plain{o}\xspace}

\newcommand{\crank}{\Vec{ct}_{rk}\xspace}

\newcommand{\corder}{\Vec{ct}_{rm}\xspace}

\newlength\myindent
\usepackage{bm}
\def\va{{\bm{a}}}

\def\vo{{\bm{o}}}

\def\vw{{\bm{w}}}

\def\mA{{\bm{A}}}
\def\mB{{\bm{B}}}

\def\bc{{\bar{c}}}

\begin{document}

\title{Scalable Private Top-$k$ Retrieval via Rank-Based Selection}    

\author{Jae-yun Kim}
\affiliation{%
  \institution{Ulsan National Institute of Science and Technology}
  \city{Ulsan}
  \country{Republic of Korea}
}
\email{yistar@unist.ac.kr}

\author{Jieun Yun}
\affiliation{%
  \institution{Ulsan National Institute of Science and Technology}
  \city{Ulsan}
  \country{Republic of Korea}
}
\email{dbswldms316@unist.ac.kr}

\author{Saerom Park}
\correspondingauthor
\affiliation{%
  \institution{Ulsan National Institute of Science and Technology}
  \city{Ulsan}
  \country{Republic of Korea}
}
\email{srompark@unist.ac.kr}

\renewcommand{\shortauthors}{Jae-yun Kim et al.}

\begin{abstract}
Privacy-preserving top-$k$ retrieval is a fundamental primitive for encrypted search and machine learning inference. Under Fully Homomorphic Encryption (FHE), existing approaches face a structural trade-off: comparison-matrix methods evaluate all pairwise comparisons independently and thus require only shallow depth, but their ciphertext count grows quadratically with input size, while tournament and sorting network methods keep ciphertext counts low but incur depth that forces frequent bootstrapping. As a result, neither approach achieves the scalability required for practical large-scale deployment. In this paper, we present \Privtopk, a scalable privacy-preserving top-$k$ retrieval algorithm based on the CKKS scheme. Our design combines tournament-style blockwise candidate refinement with a round-efficient merging schedule and a packed bootstrapping strategy, keeping the ciphertext count linear in the input size while bounding the per-round multiplicative depth.
Through extensive experiments, we demonstrate that \Privtopk achieves substantial efficiency at scale: it handles 131,072 encrypted entries, outperforms prior FHE-based top-$k$ methods by up to 46.3$\times$ at 16-bit precision, and extends to 32-bit comparisons with runtime within 1.4\% of its 16-bit configuration.
% Through extensive experiments, \red{we demonstrate that \Privtopk achieves substantial efficiency at scale: it outperforms the strongest prior top-$k$ method at matched 16-bit precision by margins that widen with $k$, from 24.1$\times$ to 31.9$\times$ at $k=4$ to 35.1$\times$ to 46.3$\times$ at $k=16$, while supporting up to 131,072 encrypted entries.}
% Through extensive experiments, we demonstrate that \Privtopk achieves substantial efficiency at scale, 11.72$\times$ to 46.34$\times$ faster than the state-of-the-art method on the highest precision level, while supporting up to 131,072 encrypted entries for various values of $k$.
\end{abstract}

%    <concept>
%        <concept_id>10002978.10002979.10002981.10011745</concept_id>
%        <concept_desc>Security and privacy~Public key encryption</concept_desc>
%        <concept_significance>500</concept_significance>
%        </concept>
%    <concept>
%        <concept_id>10002978.10003014.10003015</concept_id>
%        <concept_desc>Security and privacy~Security protocols</concept_desc>
%        <concept_significance>500</concept_significance>
%        </concept>
%  </ccs2012>

% \ccsdesc[500]{Security and privacy~Public key encryption}
% \ccsdesc[300]{Security and privacy~Security protocols}
\keywords{Fully homomorphic encryption, private top-$k$ retrieval, encrypted search}


\maketitle

\section{Introduction}\label{sec:intro}
Fully Homomorphic Encryption (FHE) enables computation on encrypted data, supporting privacy-preserving applications across healthcare, finance, and machine learning. However, FHE operations incur significant overhead and support a restricted set of arithmetic primitives, posing a challenge for tasks built around comparisons such as sorting, ranking, and selection. Recent advances in encrypted comparison~\cite{Comparison, eif, tfhecounting} have enabled applications from secure machine learning~\cite{LSTMtfhe, randomforestckks} to privacy-preserving statistics, yet FHE-based algorithms for ordering and selection, including top-$k$ retrieval, still face substantial efficiency and scalability challenges.

Top-$k$ retrieval selects the $k$ largest or smallest elements from a set of size $n$ and serves as a fundamental primitive in privacy-preserving data processing. This primitive underlies a broad range of privacy-preserving applications, including queries over encrypted databases~\cite{engorgio}, $k$-nearest-neighbor classification~\cite{guo2019k}, information retrieval~\cite{yu2013toward}, deep learning inference~\cite{gu2018securing}, and the decoding layer of FHE-based LLMs~\cite{NEXUS, LLMInfer}.

The constraints of FHE pose unique challenges for sorting and ranking: data remains encrypted throughout computation, multiplicative depth is bounded, and bootstrapping is expensive. 
Existing non-interactive approaches navigate these constraints along two axes, exhibiting a trade-off where optimizing one axis sacrifices the other. Comparison-matrix methods~\cite{BGVsort21, wordlevelsorting, TFHEkNN21, TFHEkNN22, bitwiseRankSort, ckksranksort}, including the recent MEHP~\cite{ckksranksort}, evaluate all $O(n^2)$ pairwise comparisons independently and therefore require relatively shallow multiplicative depth, but occupy approximately $n^2/2N$ ciphertexts for a slot count $N$, which grows quadratically. Tournament-style methods~\cite{NEXUS} and sorting network methods~\cite{engorgio, TFHEkNN23, kwaysorting} avoid this blowup but require $\Theta(\log n)$ to $\Theta(\log^2 n)$ comparison stages, forcing repeated bootstrapping. To our knowledge, no prior non-interactive method bounds both axes simultaneously, although the common choice of a small $k$ under large $n$ in applications such as \knn classification~\cite{TFHEkNN21}, database queries~\cite{ilyas2008survey}, and beam search in Transformer decoding~\cite{vaswani2017attention} admits a dedicated strategy.

In this paper, we close this gap with \Privtopk, a scalable private top-$k$ retrieval algorithm based on the CKKS scheme~\cite{cheon2017homomorphic} that bounds ciphertext count and per-round multiplicative depth simultaneously. Our contributions are as follows:
\begin{itemize}[nosep,leftmargin=1.2em]
\item A shallow-depth rank-based selection primitive, \Rankselect (Section~\ref{sec:sortingbyrankvector}), that computes the full rank vector for up to $\sqrt{N}$ packed elements in a single ciphertext replacing the separate encrypted tie-breaking phase of prior work with plaintext-offset tie-breaking.
\item A scalable private top-$k$ framework, \Privtopk (Section~\ref{sec:topk}), that combines blockwise candidate reduction, a round-minimizing merging schedule, and a layout-aware packed bootstrapping strategy to keep the ciphertext count linear in $n$ while bounding the per-round multiplicative depth.
\item An evaluation at input sizes up to 131,072 encrypted elements and precisions up to 32 bits (Section~\ref{sec:experiments}), showing that \Privtopk outperforms MEHP~\cite{ckksranksort}, NEXUS~\cite{NEXUS}, and Engorgio~\cite{engorgio} across the evaluated range. We further instantiate \Privtopk in an end-to-end encrypted similarity search on the SIFT10K benchmark.
\end{itemize}

\section{Preliminaries}\label{sec:prelim}

% In this section, we provide essential background on Fully Homomorphic Encryption (FHE), including advanced operations such as encrypted sign and indicator functions, which are key to enabling encrypted comparisons. We then present our linear transformation primitives and corresponding packing strategy, which serve as foundational tools for efficiently implementing our sorting and top-$k$ retrieval algorithms.
In this section, we provide essential background on Fully Homomorphic Encryption (FHE) and on the encrypted sign and equality functions that enable comparisons on encrypted data.

\noindent\textbf{Notation.} 
Matrices are represented by bold uppercase letters (e.g., $\mA$), and vectors by bold lowercase letters (e.g., $\va$). Message vectors for encryption with slot count $N$ are denoted by letters with a bar on top (e.g., $\plain{a} \in \R^N$).  Ciphertexts are represented by italic letters with an arrow above (e.g., $\ct$). Unless otherwise specified, indices start at $0$. To enhance clarity, we use a consistent notation for homomorphic operations and algorithms (e.g., $\Mult(\cdot,\cdot)$), which applies contextually to operations on real numbers, element-wise operations on message vectors, or homomorphic operations on ciphertexts. 
A closed interval is denoted by $[l, u]$, and the set of integers within a closed interval by $[l,u]_\Z = [l,u] \cap \Z$. $\Z_p$ is defined as $[0, p-1]_\Z$.
Table~\ref{tab:notations} provides a summary of key parameters and algorithm-specific variables used throughout the paper.

\noindent\textbf{Threat Model and Scope.} We consider a non-interactive two-party setting in which a client holds private data and a semi-honest server performs the computation. The client generates the FHE keys and transmits the evaluation key together with its encrypted inputs; the server executes the top-$k$ retrieval algorithm using only ciphertexts and the evaluation key, and returns the encrypted result. 
All intermediate values remain hidden under IND-CPA security, so the server learns no information about the encrypted values beyond the public parameters (e.g., $n$, $k$, and $p$) and metadata of the computation (e.g., packing configuration). The IND-CPA$^\text{D}$ leakage of CKKS~\cite{LiMicciancio2022} arises only when an adversary observes decryptions of homomorphically evaluated ciphertexts; here the server never decrypts and the client decrypts only its own outputs, so the server never obtains the decryptions the attack requires. Integrity against a server that deviates from the protocol, and the verifiable computation it would require, are outside our scope. Since no interaction is needed beyond the initial key and data transfer, \Privtopk can serve as a generic top-$k$ primitive within higher-level privacy-preserving protocols, provided the enclosing protocol likewise withholds decrypted results from the evaluating party.

\begin{table}[!tb]
\renewcommand{\arraystretch}{1.3}
\caption{Summary of Notation.}
\label{tab:notations} 
% \vskip 0.15in
\centering
\begin{tabular}{cl}
\toprule
\multicolumn{1}{c}{\bfseries Variable} & \multicolumn{1}{c}{\bfseries Description} \\ 

\hline
$N$             & Slot count of the \CKKS ciphertext \\
$n$             & Length of the input array \\
$k$             & Number of top elements to retrieve \\
$T_i$           & Number of ciphertexts in round $i$ \\
$u_i$           & Size of sub-array processed in round $i$ \\
$n_i$           & Total number of elements in round $i$ \\
\bottomrule
\end{tabular}
\end{table}

\subsection{Fully Homomorphic Encryption} \label{sec:homomorphic encryption}
Fully Homomorphic Encryption (FHE)~\cite{gentry2009fully} enables arbitrary computation on encrypted data without decryption. Our work uses the \CKKS scheme~\cite{cheon2017homomorphic}, which supports approximate arithmetic over complex numbers and SIMD-style parallelism. Given encrypted vectors $\ct_x, \ct_y$ of plaintexts $\plain{x}, \plain{y} \in \mathbb{C}^N$, homomorphic operations such as addition (\Add), multiplication (\Mult), and slot-wise rotations (\Rot) are applied element-wise across all $N$ slots, enabling efficient batch processing.

Compared to CKKS, TFHE supports bit-level comparisons but lacks SIMD, while BGV and BFV offer exact arithmetic with stricter parameter constraints for SIMD; these alternatives are less suited to large-scale data. A key difficulty across CKKS, BGV, and BFV is the limited number of multiplications. Once the budget is exhausted, a bootstrapping operation~\cite{cheon2018bootstrapping, BFVboot} restores it, at a cost that dominates every other homomorphic operation. Bootstrapping is therefore the dominant cost of any deep encrypted computation, and minimizing the number of bootstrapping is our main design direction.
As a result, we leverage CKKS's SIMD packing and design a low-depth algorithm to achieve low computational cost at large input sizes.

\subsection{Encrypted Comparison Primitives and Precision Extension}\label{sec:comparison}

We use two polynomial-approximation primitives for inequality and equality comparisons: the encrypted sign function (\ESF) and the encrypted equality function (\EIF), as proposed in \cite{Comparison} and \cite{eif}, respectively. 
Both functions are designed to be compatible with the \CKKS scheme by approximating their respective comparison operations using polynomial compositions. 

The \ESF~\cite{Comparison} approximates the normalized sign function $\sign_p(x) = (\mathrm{sgn}(x)+1)/2$ on $[-p,p]_\Z$, that is, $1$ if $x > 0$, $0.5$ if $x = 0$, and $0$ if $x < 0$. The \EIF~\cite{eif} approximates $\Eqtest_p(x,y) = 1$ if $x = y$ and $0$ otherwise, for $x, y \in \Z_p$. Both use iterative polynomial compositions, with the composition count chosen to bound the approximation error on valid integer inputs; we formalize this guarantee as $(\alpha,\epsilon)$-closeness in Definition~\ref{def:closeness} in Section~\ref{sec:sortingbyrankvector}.

\noindent\textbf{Encoding.} Since $\ESF$ operates on discrete numbers, real-valued inputs are scaled and rounded to $\Z_p$ before encoding; we assume input ciphertext entries lie in $\Z_p$ throughout this paper. Finer quantization requires a larger $p$, for which we adopt a segmented encoding that splits each value into low-precision segments and combines their per-segment comparison results; we defer the construction to Appendix~\ref{app:highprec} and evaluate it in Section~\ref{exp:highprec}.

% \noindent\textbf{Encoding and High-Precision Extension.} Since $\ESF$ operates on discrete numbers, real-valued inputs are scaled and rounded to $\Z_p$ before encoding; we assume input ciphertext entries lie in $\Z_p$ throughout this paper. 
% % Non-integer data (rational or real values) is rounded and discretized to $\Z_p$ before encoding. 
% However, finer quantization of real-valued inputs requires higher precision (large $p$ for $\ESF$), for which we adopt the segmented encoding: each high-precision value is split into low-precision segments, one per ciphertext at a shared slot index. Comparisons are performed per segment, then combined via the iterative formula:
% \begin{equation} \label{eq:highprec}
%     b_h + 4\,b_h(1 - b_h)(b_l - b_h) = 
%     \begin{cases} 
%         b_l & \text{if } b_h = 0.5,  \\ 
%         b_h & \text{otherwise,}
%     \end{cases}
% %
% \end{equation}
% where $b_h, b_l \in \{0, 0.5, 1\}$ are the higher- and lower-segment comparison outputs. The key insight is that $4b_h(1{-}b_h)$ equals $1$ when $b_h{=}0.5$ (i.e., high segments are equal) and $0$ otherwise, acting as a selector that propagates the lower-segment result only when needed. We adopt this encoding in Section~\ref{sec:topkandhighprec} for 32-bit precision evaluation.

\section{Rank-Based Selection over Packed Ciphertexts}\label{sec:sortingbyrankvector}

This section develops the core building blocks of \Privtopk for rank-based selection over packed ciphertexts. Section~\ref{sec:linearoperation} establishes the ciphertext packing layout and the associated linear transformations, Section~\ref{sec:rankselect} introduces \Rankselect, and Section~\ref{sec:bootpacked} presents \textsf{BootPacked}, which exploits the sparsity of the packing layout to amortize bootstrapping across multiple ciphertexts.

\subsection{Ciphertext Packing and Linear Operations}\label{sec:linearoperation}

\noindent\textbf{Input Ciphertext Packing.}
We assume the unit array size $n$ is a power of two; arbitrary lengths are handled by padding with 0 for largest-$k$ selection or with $p-1$ for smallest-$k$ selection. Given an input vector $\va \in \mathbb{Z}_p^n$, we place $\va$ in the first row of an otherwise zero-valued $n \times n$ matrix, whose entry at row $i$ and column $j$ we denote by $a_{ij}$, and pack the matrix in row-major order into a CKKS message. The remaining $n^2 - n$ slots are reserved for the comparison matrix of $\va$ built in Section~\ref{sec:rankselect}, which is what restricts a single \Rankselect to $n \leq \sqrt{N}$. When $N = n^2 \cdot l$, $l$ such matrices are packed consecutively into a single ciphertext, allowing all subsequent operations to process $n \cdot l$ input elements in parallel. All algorithms in this paper assume this packing layout.
The linear transformations introduced below operate independently on each packed submatrix, so it suffices to describe their behavior on a single $n \times n$ submatrix.

% \vspace{0.5em}

\noindent\textbf{Recursive Rotation and Summation} (\rotsum)\textbf{.}
We define a fundamental primitive, \rotsum, which aggregates or replicates values through recursive rotations and additions. Given an interval size $q$, repetition count $r$, and rotation direction $s \in \{0,1\}$, it performs
\[
\ct \gets \ct + \Rot\!\left(\ct, (-1)^s \cdot qr / 2^i\right),
\]
for $i = 1, \ldots, \log_2 r$, where $r$ is a power of two and $1 \leq qr \leq N$. Setting $s=0$ performs recursive summation, whereas $s=1$ replicates values into designated empty slots. Based on \rotsum, we define the following encrypted linear transformations over ciphertexts encoding $n \times n$ matrices:
\vspace{0.3em}
\begin{itemize}[nosep,leftmargin=1.2em]
\item $\rowsum_n(\ct) := \rotsum(\ct, n, n, 0)$: Sums the rows, placing $\sum_i a_{ij}$ in the first row.
\item $\colsum_n(\ct) := \rotsum(\ct, 1, n, 0)$: Sums the columns, placing $\sum_j a_{ij}$ in the first column.
\item $\copyr_n(\ct_r) := \rotsum(\ct_r, n, n, 1)$: Replicates the first row into all rows.
\item $\copyc_n(\ct_c) := \rotsum(\ct_c, 1, n, 1)$: Replicates the first column into all columns.
\item $\rowtrans_n(\ct_r) :=  \rotsum(\ct_r, n-1, n, 1)$: Transposes the first row to the first column.
\item $\coltrans_n(\ct_c) :=   \rotsum(\ct_c, n-1, n, 0)$: Transposes the first column to the first row.
\end{itemize}
\noindent

\begin{figure}[t]
\centering
\includegraphics[width=\linewidth]{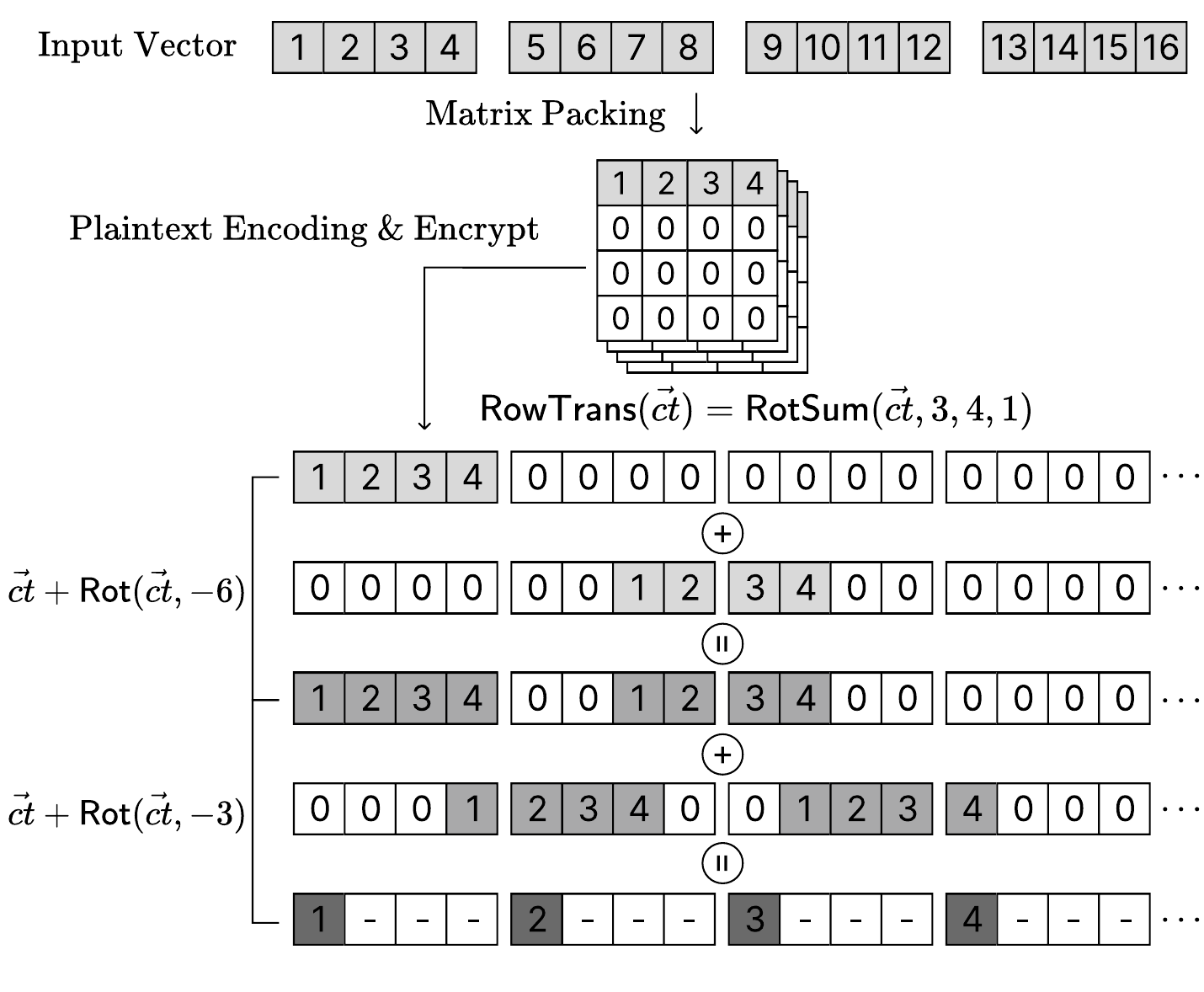}
\caption{An illustrative example of the packing process for an array of size 16 with sub-array size 4, followed by \rowtrans on the resulting $4 \times 4$ submatrices.}
\label{fig:subarraypacking}
\end{figure}

The \textsf{Copy} and \textsf{Trans} operations assume that only the first row or column of each packed sub-matrix holds nonzero values. Since their recursive rotations may populate other slots, the binary masks $\rowmask, \colmask \in \{0,1\}^N$ are applied before or after each operation as required: $\rowmask$ (resp.\ $\colmask$) stores ones in the first row (resp.\ first column) of every $n \times n$ sub-matrix and zeros elsewhere, so multiplying by it retains only that row or column. The variants $\rowmask_k$ and $\colmask_k$ retain only the first $k$ entries of that row (resp.\ column). Figure~\ref{fig:subarraypacking} illustrates the packing layout and the resulting $\rowtrans$ operation.

% \section{Private Rank-Based Selection Algorithm}\label{sec:sortingbyrankvector}

\subsection{Private Rank-Based Selection} \label{sec:rankselect}

We present \Rankselect, a private rank-selection primitive for inputs of length $n\leq\sqrt{N}$. It selects and rearranges the input by rank, serving as the single-ciphertext building block for top-$k$ selection. Larger inputs are handled by the tournament framework in Section~\ref{sec:topk}, which applies \Rankselect independently to sub-arrays.
\Rankselect follows the comparison-matrix paradigm adopted by recent CKKS-based sorting methods~\cite{bitwiseRankSort,BGVsort21,wordlevelsorting,TFHEkNN21,TFHEkNN22}, particularly MEHP~\cite{ckksranksort}, while introducing two key improvements: (i) in the rank-extraction step, replacing MEHP's modified-ESF evaluation with the faster, dedicated encrypted equality test of~\cite{eif}, and (ii) in the comparison-matrix construction, integrating plaintext-offset tie-breaking into comparison-matrix construction, eliminating the separate tie-breaking phase.

\Rankselect consists of the following three phases: 
\begin{enumerate}[nosep,leftmargin=1em,labelwidth=*,align=left,label=(\arabic*)]
    \item Construct the comparison matrix $\mB\in\{0,1\}^{n\times n}$ (Section~\ref{sec:comp_mat}).
    \item Compute the rank vector $\vw\in\Z_n^n$ (Section~\ref{sec:rank}).
    \item Reorder the input according to $\vw$ (Section~\ref{sec:reorder}).
\end{enumerate}

\subsubsection{Building Comparison Matrix}\label{sec:comp_mat}
For a ciphertext $\ct_{\text{in}}$ containing an input vector $\va=\{a_i\}_{i=0}^{n-1}$, we construct a comparison matrix $\mB\in\{0,1\}^{n\times n}$ whose entries are defined as
\[
b_{ij}=
\begin{cases}
\sI(a_i\ge a_j), & \text{if } i<j,\\
\sI(a_i>a_j), & \text{otherwise},
\end{cases}
\]
where the diagonal entries satisfy $b_{ii}=\sI(a_i>a_i)=0$.
To compute an encrypted approximation of $\mB$, we first replicate $\va$ across rows using $\copyr_n$ and across columns using $\copyc_n\circ\rowtrans_n$. Subtracting the resulting ciphertexts yields the pairwise difference $\ct_{df}=\ct_{cc}-\ct_{rc}$, to which we apply the encrypted sign function $\ct_B=\ESF_{2p}(2\cdot\ct_{df}+\skewmask)$. The $\Rankvec$ procedure of Algorithm~\ref{alg:ranksort} summarizes these steps.
The offset mask $\skewmask$ embeds the tie-breaking rule directly into the comparison matrix by assigning $+1$ to the upper triangle and $-1$ to the diagonal and lower triangle of each packed submatrix. Consequently, a single evaluation of $\ESF_{2p}$ simultaneously produces non-strict and strict comparisons while ensuring that all inputs remain within the valid domain $[-2p,2p]_\Z$. Unlike MEHP~\cite{ckksranksort}, which performs tie breaking in a separate encrypted phase, \Rankselect resolves ties during comparison-matrix construction without additional ciphertexts.
Proposition~\ref{thm:esf} shows that $\ESF_{2p}(2(x-y)+s)$ provides an $(\alpha,\epsilon)$-close approximation for constructing $\mB$.

\begin{definition}[\((\alpha, \epsilon)\)-closeness~\cite{Comparison}]\label{def:closeness}
Let \(f\) be a plaintext function and \(F\) be its approximation of \(f\) in an encrypted domain.  
Then, \(F\) is \((\alpha, \epsilon)\)-close to \(f\) if $\left| F(x) - f(x) \right| < 2^{-\alpha}$ for all $|x| > \epsilon$.
\end{definition}

\begin{proposition}[restate=thmesf]\label{thm:esf}
% \begin{restatable*}{prop}{thmesf}\label{thm:esf}
For $\epsilon < 1$, assume $\ESF_{2p}$ is \((\alpha, \epsilon)\)-close to $\sign_{2p}$ on $[-2p, 2p]_\Z$. For $s \in \{-1, 1\}$, define
\[
f_s(x,y) := \begin{cases}
\sI(x > y), & \text{if } s = -1 \\
\sI(x \geq y), & \text{if } s = 1
\end{cases}.
\]
Then for all $x, y \in \Z_p$,
\[
\left| \ESF_{2p}(2(x-y)+s) - f_s(x,y) \right| < 2^{-\alpha}.
\]
% \end{restatable*}
\end{proposition}
\begin{proof}
See Appendix \ref{app:proofesf}.
\end{proof}

\begin{figure*}[!tbh]
\centering
\includegraphics[width=\textwidth]{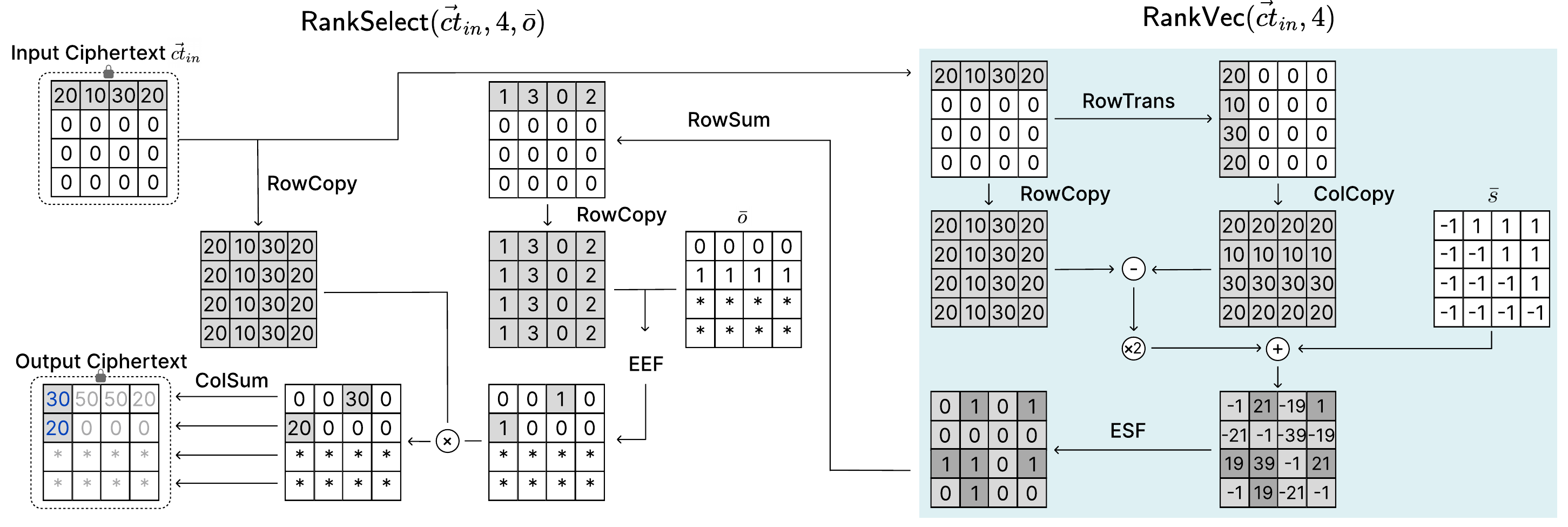}
\caption{An illustrative example of \Rankselect for selecting the top-2 elements on a $4\times 4$ matrix (16 slots), where $\ast$ denotes slots whose values are irrelevant to the output.}\label{fig:rankselect}
\end{figure*}

% To compute an encrypted approximation of $\mB$, we perform the following steps using homomorphic operations defined in Sections~\ref{sec:prelim}:
% \begin{enumerate}[nosep,leftmargin=1.2em]
%     \item Obtain $\ct_{rc} = \copyr_n(\ct_{\text{in}})$, where each row is a copy of the input array.
%     \item  Obtain $\ct_{cc} = \copyc_n(\rowtrans(\ct_{\text{in}}))$, where each column is a copy of the input array.
%     \item Compute $\ct_{df} = \ct_{cc} - \ct_{rc}$.
%     \item Apply the encrypted sign function $\ESF_{2p}$ to obtain the encrypted comparison matrix $\ct_B$: $\ct_B = \ESF_{2p}(2\cdot\ct_{df} + \skewmask)$.
% \end{enumerate}
% The offset mask $\skewmask$ encodes offset matrices, each assigning $-1$ (for $\sI(x > y)$) on its diagonal and lower triangle and $+1$ (for $\sI(x \geq y)$) to its upper triangle, ensuring all inputs to $\ESF_{2p}$ lie within the valid domain $[-2p, 2p]_\Z$. Proposition~\ref{thm:esf} shows that $\ESF_{2p}(2(x - y) + s)$ provides an $(\alpha, \epsilon)$-close approximation to construct $\mB$.

\subsubsection{Computing Encrypted Rank Vector}\label{sec:rank}
Given the encrypted comparison matrix $\ct_B$, we compute the encrypted rank vector $\crank$ by applying the row-summation operator:
\[
\crank = \rowsum_n(\ct_B).
\]
We assign rank $0$ to the largest element, so the rank of $a_j$ counts the elements that outrank it, with ties settled by index order. The $j$-th column of $\mB$ encodes exactly these comparisons, and its sum therefore gives the rank of $a_j$. The summation is performed by $\rowsum_n$, resulting in an encrypted rank vector in the first row. For example, the input $\va=(3,12,10,5,6)$ yields the rank vector $\vw=(4,0,1,3,2)$.
The following proposition establishes the correctness of this construction.
% \begin{restatable*}{prop}{propurankvector}\label{thm:urankvector}
\begin{proposition}[restate=propurankvector]\label{thm:urankvector}
Let $\ct_B$ be the encrypted comparison matrix of the input array $\va\in\Z_p^n$ constructed as described in Section~\ref{sec:comp_mat}. Then, $\crank=\rowsum_n(\ct_B)$ correctly encrypts the rank vector $\vw\in\Z_n^n$, where ties are broken by index order; that is, if $a_i=a_j$ and $i<j$, then $w_i<w_j$.
\end{proposition}
\begin{proof}
See Appendix~\ref{app:proofofurankvector}.
\end{proof}
% The $\Rankvec$ procedure of Algorithm~\ref{alg:ranksort} computes $\crank$.
The $\Rankvec$ procedure of Algorithm~\ref{alg:ranksort} computes $\crank$ with the row-copied input $\rc$ reused in the extraction step.

\begin{algorithm}[tb]
% \caption{Private Rank-Based Selection Algorithm}\label{alg:ranksort}
\caption{Private Rank-Based Selection Algorithm ($\Rankselect$, $\Rankvec$)}\label{alg:ranksort}

\begin{algorithmic}[1]
\PROC $\Rankselect(\ct_{\text{in}}, n, \targetvec)$: \hfill {\small$\triangleright$ selection from $n$ candidates}

\STATE $\rankvec, \rc \leftarrow \Rankvec(\ct_{\text{in}}, n)$
\STATE $\rankvec' \leftarrow \copyr_n(\rowmask \cdot \rankvec)$
\STATE $\corder \leftarrow \EIF_n(\rankvec', \targetvec)$ \COMMENT{target ranks encoded in $\targetvec \in \Z_n^N$}
\STATE $\res \leftarrow \colsum_n(\Mult(\rc, \corder))$
\STATE \textbf{Return} $\res$  \COMMENT{selected entries of target rank}
\end{algorithmic}

\begin{algorithmic}[1]
\PROC $\Rankvec(\ct_{\text{in}}, n)$ : \hfill {\small$\triangleright$ rank vector computation}

\STATE $\rc \leftarrow \copyr_n(\ct_{\text{in}})$
\STATE $\cc \leftarrow \copyc_n ( \colmask\cdot \rowtrans_n(\ct_{\text{in}}))$
\STATE $\ct_{df} \leftarrow \cc - \rc$
\STATE $\cm \leftarrow \ESF_{2p}(2\cdot \ct_{df} +\skewmask)$ \COMMENT{comparison-matrix}
\STATE $\rankvec \leftarrow \rowsum_n(\cm)$
\STATE \textbf{Return} $\rankvec$, $\rc$ \COMMENT{rank vector and row-copied input}
\end{algorithmic}

\end{algorithm}

\subsubsection{Reordering Encrypted Data}\label{sec:reorder}
From the rank vector $\crank$, we simultaneously extract the entries at $k$ target ranks and reorder them into $\ct_{\text{out}}$. We first replicate $\crank$ across rows to obtain $\crank' = \copyr_n(\rowmask \cdot \crank)$, so that each row can be searched for a different rank in parallel. Let $\targetvec_{k,n} \in \Z_n^N$ be a row-wise packed $k \times n$ matrix, each of whose columns contains the same order vector $\vo = (0, 1, \ldots, k-1)$ specifying the ranks to be extracted in descending order. Setting $k = n$ recovers a full sort. Applying the equality test $\EIF_n(\crank', \targetvec_{k,n})$ yields a rank mask $\corder$ in which each row is a one-hot vector locating the entry of the corresponding target rank. We then compute
\begin{align}
    \ct_{\text{out}} &= \colsum_n(\Mult(\rc, \corder)), \label{eq:sort}
\end{align}
where the rank mask retains only the desired element in each row and $\colsum_n$ deposits the selected entries into the first column. If a row-wise layout is needed, apply $\coltrans_n$ to $\bc \cdot \ct_{\text{out}}$.

Algorithm~\ref{alg:ranksort} outlines \Rankselect, and Figure~\ref{fig:rankselect} illustrates the selection of the top-2 elements out of 4 candidates.

\noindent\textbf{Cost Analysis.} \Rankselect consists of 6 $\rotsum$ operations ($6 \log n$ $\Rot$ in total), two plaintext multiplications for masking, one ciphertext multiplication $\Mult$ for selection, and one call each of $\ESF_{2p}$ and $\EIF_n$. The total multiplicative depth is $O(\log p + \log n)$ from $\ESF_{2p}$ and $\EIF_n$, plus three additional levels from the maskings and $\Mult$.

\subsection{Bootstrapping with Packed Ciphertexts}\label{sec:bootpacked}
When the multiplicative depth of \Rankselect exceeds the available budget, we place the required refresh between $\Rankvec$ and the equality test. At this point, the rank vector occupies only the first row of each $u\times u$ submatrix, so each of the $T$ ciphertexts holds only $N/u$ meaningful values among its $N$ slots. Since CKKS bootstrapping costs the same regardless of slot occupancy, \textsf{BootPacked} packs up to $u$ such ciphertexts into one before bootstrapping and unpacks them afterward. This reduces the bootstrapping count from $T$ to $\lceil T/u\rceil$ at the cost of $2T$ rotations and plaintext maskings. Section~\ref{sec:topk} builds directly on this primitive to reduce bootstrapping count. Appendix~\ref{app:bootpacked} gives the full procedure.

\section{Private Top-$k$ Retrieval}\label{sec:topk}
Building on \Rankselect (Algorithm~\ref{alg:ranksort}), we present \Privtopk, a scalable private top-$k$ retrieval algorithm that simultaneously bounds ciphertext count and per-round multiplicative depth, overcoming the tradeoff faced by prior FHE-based top-$k$ algorithms. An array of size $n\le\sqrt{N}$ fits within a single ciphertext, for which \Rankselect$(\ct_{\text{in}}, n, \targetvec_{k,n})$ already returns the top-$k$ result; \Privtopk scales this beyond the single-ciphertext limit through a hierarchical tournament framework.

\noindent\textbf{Three stages of candidate reduction.}
\Privtopk progressively reduces the candidate set through repeated applications of \Rankselect. Starting from $n_0=n$ candidates packed into a set of ciphertexts $\CT=\{\ct_t\}_{t=0}^{T_0-1}$, it proceeds through the following stages according to the number of remaining candidates $n_i$ at iteration $i$:
\begin{enumerate}[nosep,leftmargin=1em,labelwidth=*,align=left, label=(\arabic*)]
    \item \textbf{Multi-ciphertext Stage} (Section~\ref{sec:topkmult}) handles large inputs whose candidates span multiple ciphertexts. $\BlocktopkM$ applies \Rankselect to the ciphertexts in parallel, then merges the selected candidates while preserving a large sub-array size for the next round.
    \item \textbf{Single-ciphertext Stage} (Section~\ref{sec:topksingle}, presented first as the simpler case) begins once all remaining candidates fit within a single ciphertext. $\BlocktopkS$ repeatedly applies \Rankselect to further reduce the candidate set while $n_i>\sqrt{N}$.
    \item \textbf{Final Retrieval Stage} performs a single \Rankselect once $n_i\le\sqrt{N}$, producing the final top-$k$ result.
\end{enumerate}
Without loss of generality, we assume that $k$ is a power of two (rounding up otherwise). Since $n$ and $N$ are also powers of two (Section~\ref{sec:linearoperation}), every sub-array size $u_i$ and candidate count $n_i$ remains a power of two throughout the algorithm. Depending on the input size, one or both intermediate stages may be skipped.

\noindent\textbf{Rounds as the primary cost unit.}
Each round consists of parallel \Rankselect evaluations, linear transformations, and bootstrapping, whose operation counts are characterized in Section~\ref{sec:reorder}. By amortizing bootstrapping across ciphertexts (Section~\ref{sec:bootpacked}), \textsf{BootPacked} allows a multi-ciphertext round to incur nearly the same cost as a single-ciphertext round. Under sufficient parallelism, the evaluation time is therefore approximately proportional to the number of rounds, and minimizing it is the primary objective of the schedules developed below. 
% \Privtopk accordingly minimizes the round count first, and among the schedules achieving that count selects the one with the smallest initial sub-array size $u_0$, and therefore the fewest ciphertexts. The remainder of this section develops the sub-array schedules, the merging threshold, and the resulting selection, which applies unchanged when the ciphertext count is constrained by the available parallelism.
% \noindent\textbf{Round as the primary cost unit.} Each round consists of parallel executions of \Rankselect, linear transformations, and bootstrapping, all executing concurrently with per-round operation counts fixed by the cost analysis of Section~\ref{sec:reorder}. Since \textsf{BootPacked} amortizes bootstrapping across multiple ciphertexts (Section~\ref{sec:bootpacked}), the bootstrapping cost of a round is nearly independent of the number of ciphertexts. Consequently, a multi-ciphertext round incurs nearly the same bootstrapping cost as a single-ciphertext round. Under sufficient parallelism, the evaluation time is therefore approximately proportional to the number of rounds. Consequently, the primary objective of \Privtopk is to minimize the round count by converting available parallelism into runtime reduction. Section~\ref{exp:topkthreads} evaluates performance when parallelism is limited.

\subsection{Candidate Reduction in a Single Ciphertext}\label{sec:topksingle}
$\BlocktopkS$ handles the regime $\sqrt{N} < n_i < N/k$, in which all candidates are packed within a single ciphertext and \Rankselect is applied to its sub-arrays in SIMD fashion, so the sub-arrays are processed simultaneously at no additional cost.
Applying \Rankselect to each sub-array reduces the candidate count from $n_i$ to $n_{i+1} = n_i \cdot (k/u_i)$, so any $u_i > k$ yields a per-round reduction. We maximize this by choosing the largest permissible $u_i$ in $k < u_i \leq N/n_i$, namely $u_i = N/n_i$; the two bounds together imply the input-size condition $n_i < N/k$.

Algorithm~\ref{alg:blocktopkSingle} describes the procedure. Given an input ciphertext $\ct_{\text{in}}$ containing $n_i/u_i$ sub-arrays, each of size $u_i = N/n_i$, we first apply $\Rankselect(\ct_{\text{in}}, u_i, \targetvec_{k,u_i})$ to select the top-$k$ elements from each sub-array, storing them in the first column of their respective sub-matrices, as illustrated in Figure~\ref{fig:rankselect}. We then transpose these columns and extract the first $k$ elements of each row with appropriate maskings. If the number of remaining candidates $n_{i+1}$ exceeds $\sqrt{N}$, additional rounds of $\BlocktopkS$ are required, and the resulting blocks of $k$ candidates are regrouped into new sub-arrays of size $u_{i+1} = N/n_{i+1}$. Otherwise, the candidates are consolidated into a single $n_{i+1} \times n_{i+1}$ matrix, with $u_{i+1} = n_{i+1}$. Once $u_{i+1}$ is determined, we group every $u_{i+1}/k$ blocks of length $k$ to construct the first rows of new $u_{i+1} \times u_{i+1}$ matrices, using $\rotsum(\ct, u_i^2 - k, u_{i+1}/k, 0)$, where the $k$-length blocks are spaced $u_i^2 - k$ slots apart.

The following proposition gives the number of rounds $R_S$ required by $\BlocktopkS$.
% \begin{restatable*}{prop}{thmroundS}\label{thm:thmrounds_single}
\begin{proposition}[restate=thmroundS]\label{thm:thmrounds_single}
Suppose $n_S$ denotes the number of elements in the input at the initial round of $\BlocktopkS$ in the single-ciphertext stage, and let $u_S = N/n_S$ be the corresponding sub-array size, where $\sqrt{N} < n_S < N/k$. Then, the number of rounds required by $\BlocktopkS$ is:
\begin{equation}\label{eq:round_single}
R_S = \left\lceil \log\left(\frac{\log(\sqrt{N}/k)}{\log (u_S/k)}\right) \right\rceil .   
\end{equation}
\end{proposition}
\begin{proof}
See Appendix \ref{app:thmrounds_single}.
\end{proof}

\begin{algorithm}[tb]
\caption{Blockwise Top-$k$ Retrieval for a Single Ciphertext}
\label{alg:blocktopkSingle}

\begin{algorithmic}[1]

\REQUIRE Ciphertext $\ct_{\text{in}}$, Number of top-$k$ candidates $n_{i}$, Size of each sub-array $u_{i} = N / n_{i}$, Number of top elements to retrieve $k$.

\ENSURE A ciphertext containing the reduced top-$k$ candidates $\ct_{\text{out}}$, the updated number of candidates $n_{i+1}$, and the updated sub-array size $u_{i+1}$.

\PROC $\Blocktopk_S(\ct_{\text{in}}, n_{i}, u_{i}, k)$ : 

\STATE $\ct \leftarrow \Rankselect(\ct_{\text{in}}, u_i, \targetvec_{k,u_i})$
\STATE $\ct \leftarrow \rowmask_k\cdot \coltrans_{u_i}(\colmask\cdot\ct)$ 
\STATE $n_{i+1} \leftarrow k\cdot (n_i/u_i)$ \COMMENT{candidate number update}
\IF{$n_{i+1} > \sqrt{N}$} 
    \STATE $u_{i+1} \leftarrow N/n_{i+1}$
\ELSE
    \STATE $u_{i+1} \leftarrow n_{i+1}$ \COMMENT{single-matrix consolidation case}
\ENDIF
\STATE $\res \leftarrow \rotsum(\ct, u_i^2-k, u_{i+1}/k ,0)$
\STATE \textbf{Return} $\res$, $n_{i+1}$, $u_{i+1}$
\end{algorithmic}
\end{algorithm}

\subsection{Candidate Reduction across Multiple Ciphertexts}\label{sec:topkmult}
$\BlocktopkM$ reduces the candidate set when it spans multiple ciphertexts. At iteration $i$, it assumes $n_i$ candidates packed into sub-arrays of length $u_i$ across $T_i=u_i n_i/N$ ciphertexts, and denotes by $\tn_i=n_i/T_i$ the number of candidates per ciphertext, analogous to $n_i$ in $\BlocktopkS$. As in $\BlocktopkS$, each round reduces the total candidate count by a factor of $u_i/k$. We therefore choose the largest admissible sub-array size, $u_{\max}=2^{\floor{\log\sqrt{N}}}$, the largest power of two satisfying $k < u_i \leq \sqrt{N}$, where the upper bound is the size at which \Rankselect still accommodates an entire comparison matrix within a single ciphertext. Since a ciphertext holds $\tn_i u_i \leq N$ values, this fixes the per-ciphertext count at its minimum $\tn_i=N/u_{\max}$.

After applying \Rankselect, each ciphertext retains only $\tn_i k/u_i$ candidates. Without reorganizing these selected candidates, the next round would operate on smaller sub-arrays and hence achieve a smaller reduction factor. $\BlocktopkM$ therefore merges the selected candidates after each reduction to restore $\tn_{i+1}=N/u_{\max}$ and $u_{i+1}=u_{\max}$, so that every multi-ciphertext round retains the maximum reduction factor of $u_{\max}/k$. 
This design has two consequences:
\begin{itemize}[nosep,leftmargin=1.2em]
\item \textbf{Linear ciphertext count:} The $n_i$ candidates are distributed across $T_i = n_i u_{\max}/N$ ciphertexts, growing linearly with $n_i$ rather than quadratically as in comparison-matrix approaches.
\item \textbf{Bounded multiplicative depth:} The reduction factor $u_{\max}/k$ limits the number of \Rankselect rounds, and with it the accumulated depth and the bootstrapping cost.
\end{itemize}
% These strategies offer two main benefits: 

% \begin{itemize}[nosep,leftmargin=1.2em]
%     \item \textbf{Linear ciphertext expansion:} The packing strategy distributes $n_i$ candidates across $T_i = n_iu_0/N$ ciphertexts, scaling linearly with $n_i$ rather than quadratically as in comparison-matrix approaches.
%     \item \textbf{Bounded multiplicative depth:} The high per-round reduction rate $u_0/k$ limits the number of $\Rankselect$ rounds, preventing depth accumulation and lowering bootstrapping costs. 
% \end{itemize}

% The following sections elaborate on this design. Section~\ref{sec:merging} details the essential merging procedure, and Section~\ref{sec:blockm_alg} analyzes the resulting round complexity of $\BlocktopkM$ to validate our approach theoretically.

% \subsubsection{Merging Procedures}\label{sec:merging}
\noindent\textbf{Merging procedures.}
To consolidate the selected candidates for the next round, we consider two strategies.

\begin{itemize}[nosep,leftmargin=1.2em]
    \item \textbf{Merging ciphertexts through grouping [M1]:} We partition the ciphertexts into groups and merge within each group, preserving the sub-array size $u_{i+1} = u_i$ and keeping the per-ciphertext count fixed at $\tn_{i+1} = \tn_i$. The output is a smaller number of ciphertexts, each fully packed with $\tn_i$ candidates.
    \item \textbf{Merging ciphertexts into one [M2]:} When the total candidate count falls below $N/k$, all ciphertexts merge into a single one, concluding the multi-ciphertext stage. The next round runs $\BlocktopkS$ if $n_{i+1} > \sqrt{N}$, and the final \Rankselect otherwise. The merging condition can be tightened to lower evaluation cost, as derived in Section~\ref{sec:unified_topk}.
\end{itemize}
%
% Algorithm~\ref{alg:merge} 

Appendix~\ref{app:merge} presents the $\Merge$ procedure, which consolidates $L$ ciphertexts whose top-$k$ elements are aligned in the first column of each $u \times u$ sub-matrix. For \textbf{M1}, $\Merge$ is applied within each group of $L = u_i/k$ ciphertexts, so that $\tn_i \cdot k/u_i \cdot L = \tn_i$ and the resulting $T_{i+1} = kT_i/u_i$ ciphertexts are again fully packed. For \textbf{M2}, $\Merge$ is applied across all $L = T_i$ ciphertexts of the round, yielding a single consolidated ciphertext. In both cases $\Merge$ permutes the selected candidates into the layout expected by the next \Rankselect.

% \begin{algorithm}[tb]
% \caption{Merge Algorithm}\label{alg:merge}
% \textbf{Input:} Ciphertexts obtained by $\Rankselect$, $\CT_{\text{in}} = \{\ct_t\}_{t=0}^{L-1}$, Number of candidates after the preceding \Rankselect $n$, Size of each sub-array $u_{i}$, Number of top elements to retrieve $k$.

% \textbf{Output:} A single ciphertext containing $n$ elements, $\ct_{\text{out}}$, and the updated sub-array size $u_{i+1}$.

% \textbf{Procedure} $\Merge(\CT_{\text{in}}, n, u_{i},k)$:\hfill\mbox{}

% \begin{algorithmic}[1]
% \STATE $L\leftarrow |\CT_{\text{in}}|$, $u_{i+1}\leftarrow \min(N/n,n)$
% \STATE $\ct' \leftarrow 0$ 
% \STATE $r_0, r_1 \leftarrow \ceil{u_i/u_{i+1}}, \ceil{u_{i+1}/u_i}$
% \FOR[ciphertext aggregation]{$t=0\text{ to }L-1$}
%     \STATE $(t_0, t_1)\leftarrow ({t\%r_0},\floor{t/r_0})$
%     \STATE $\ct' \leftarrow \ct' +\Rot(\ct_t, -(u_{i+1} \cdot t_0+u_ik\cdot t_1))$
% \ENDFOR
% \STATE $\ct' \leftarrow \rotsum(\ct', u_i^2-kL/r_1, u_{i+1}/(kL),0)$
% \STATE $\res \leftarrow \rotsum(\ct', u_{i+1}^2-1,kL/r_1,0)$
% \STATE \textbf{Return} $\res$, $u_{i+1}$
% \end{algorithmic}
% \end{algorithm}

% \subsubsection{\texorpdfstring{$\BlocktopkM$}{BlockTopkM} Algorithm}\label{sec:blockm_alg}

Algorithm~\ref{alg:blocktopkm} implements $\BlocktopkM$, the per-round reduction in the multi-ciphertext stage: parallel $\Rankselect$ across the $T_i$ ciphertexts, followed by the \textbf{M1} merge that consolidates them into $T_{i+1} = kT_i/u_i$ fully packed ciphertexts. The \textbf{M2} regime, which merges into a single ciphertext and transitions to the single-ciphertext pipeline, is handled in the unified framework of Section~\ref{sec:unified_topk}.

% \red{Bootstrapping in $\BlocktopkM$ is performed collectively through the $\textsf{BootPacked}$ algorithm of Section~\ref{sec:bootpacked}, invoked at two points of each round. The first lies inside the parallel $\Rankselect$ calls, at the step identified in Appendix~\ref{app:rkselect_bts}. The second immediately follows the \textbf{M1} merge: the merged outputs retain the sparse first-row layout for \textsf{BootPacked} with reduced ciphertext count, so the $T_{i+1}$ ciphertexts are packed and bootstrapped in the same manner before entering the next round.
% }

% In the multi-ciphertext stage, the initial count $n_0$ determines how many $\BlocktopkM$ rounds are needed for the candidate count to reach the \textbf{M2} merge threshold. The following proposition gives the round complexity as a function of $n_0$, with a constant sub-array length $u_\text{max}=2^{\floor{\log \sqrt N}}$.

The following proposition gives the number of rounds at the largest admissible sub-array size $u_{\max} = 2^{\floor{\log \sqrt N}}$, which maximizes the per-round reduction factor.

% \begin{restatable*}{prop}{thmroundsmulti}\label{thm:thmrounds_multi}
\begin{proposition}[restate=thmroundsmulti]\label{thm:thmrounds_multi}
Consider an initial packing of $n_0 \geq N/k$ elements across $T_0=n_0u_0/N > 1$ ciphertexts, with constant sub-array length $u_0=u_i =u_{\text{max}}$. Given a threshold $\tau < N/k$ for \textbf{M2} merging, the required number of rounds $R_M$ for $\BlocktopkM$, where $n_{R_M} \cdot k/u_{0}\leq \tau$, is given by:
\[
R_M \;=\;  \left\lceil \frac{\log (n_0/\tau)}{ \log (u_0/k)} \right\rceil -1.
\]
\end{proposition}
\begin{proof}
See Appendix~\ref{app:thmrounds_multi}.
\end{proof}

\begin{algorithm}[tb]
\caption{Blockwise Top-$k$ Retrieval for Multiple Ciphertexts}\label{alg:blocktopkm}

\begin{algorithmic}[1]

\REQUIRE Ciphertexts $\CT_{\text{in}} = \{\ct_t\}_{t=0}^{T_i-1}$, Number of top-$k$ candidates over all arrays $n_{i}$, Size of each sub-array $u_{i}$, Number of top elements to retrieve $k$.

\ENSURE Ciphertexts containing the reduced top-$k$ candidates $\CT_{\text{out}}$, the updated number of elements per ciphertext $n_{i+1}$, and the updated sub-array size $u_{i+1}$.

\PROC $\textsf{BlockTopk}_{M}(\CT_{\text{in}}, n_{i}, u_{i}, k)$ : 

\STATE $T_i\leftarrow (n_iu_i)/N$ \COMMENT{$|\CT_{\text{in}}| = (n_i u_i)/N$} 
\FOR{$t=0$ \TO $T_i-1$ (\textit{in parallel})} 
    \STATE $\ct'_t \leftarrow \colmask_k\cdot \Rankselect (\ct_t, u_i, \targetvec_{k,u_i})$
\ENDFOR
\STATE $L\leftarrow u_i/k$, $T_{i+1} \leftarrow T_i/L$  
\STATE $n_{i+1}\leftarrow k\cdot (n_i/u_i)$
\FOR[\textbf{M1} merge]{$s=0$ \TO $T_{i+1}-1$ (\textit{in parallel})}        
    \STATE $(l_0, l_1) \leftarrow (Ls, L(s+1)-1)$
    \STATE $\ct''_s, u_{i+1} \leftarrow \Merge(\{\ct'_t\}_{t=l_0}^{l_1},  n_{i+1}/T_{i+1}, u_i, k)$ 
\ENDFOR
\STATE $\CT_{\text{out}}\leftarrow \{\ct''_s\}_{s=0}^{T_{i+1}-1}$
\STATE \textbf{Return} $\CT_{\text{out}}$, $n_{i+1}$, $u_{i+1}$
\end{algorithmic}
\end{algorithm}

\begin{figure*}
    \centering
    \includegraphics[width=0.99\textwidth]{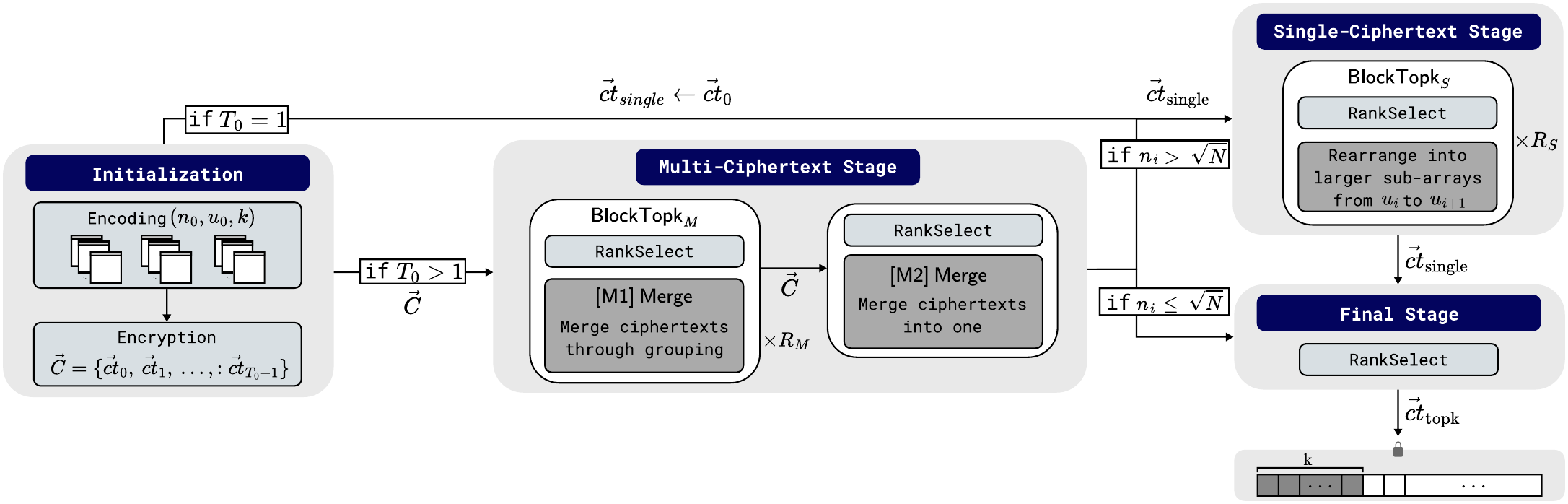}
    \caption{An overview of $\Privtopk$ algorithm}
    \label{fig:overview}
\end{figure*}

\subsection{Private Top-$k$ Retrieval Algorithm}\label{sec:unified_topk}

This section combines the preceding components into \Privtopk and derives the merging threshold $\tau$ for \textbf{M2}, which determines the transition from the multi-ciphertext stage to the single-ciphertext stage.

Given input ciphertexts containing $n_0$ elements in total, \Privtopk begins in the multi-ciphertext stage when $T_0>1$. It repeatedly applies $\BlocktopkM$ until the candidate count after the next reduction satisfies $n_{i+1}\leq\tau$. An \textbf{M2} merge then consolidates the remaining candidates into a single ciphertext. In the single-ciphertext stage, $\BlocktopkS$ further reduces the candidate set until $n_{i+1}\leq\sqrt{N}$, after which a final \Rankselect returns the top-$k$ elements. Algorithm~\ref{alg:unifiedtopk} summarizes the procedure, and Figure~\ref{fig:overview} illustrates its execution. No global top-$k$ element is discarded: each has fewer than $k$ larger elements in the whole set, hence fewer than $k$ within its sub-array, and is therefore retained by the local selection, while $\Merge$ only rearranges the selected candidates.

% An \textbf{M2} merge is feasible whenever $n_{i+1}<N/k$, but performing it at the earliest feasible point need not minimize the overall cost. Delaying the merge preserves a sub-array size close to $u_{\max}$, allowing each additional $\BlocktopkM$ round to reduce the candidate set by a larger factor than a $\BlocktopkS$ round operating with the smaller sub-array size $N/n_{i+1}$. Moreover, \textsf{BootPacked} makes the bootstrapping costs of multi- and single-ciphertext rounds comparable (Section~\ref{sec:bootpacked}), so the larger reduction comes at little additional cost.

% Delaying the merge past a certain point, however, increases the number of subsequent $\BlocktopkM$ rounds. We therefore seek the largest merging threshold that preserves the minimum total round count. Among merging points with the same round count, this threshold transitions to the single-ciphertext stage as early as possible, avoiding unnecessary multi-ciphertext computation. The following proposition derives this threshold together with the resulting round count.

\noindent\textbf{Merging threshold.} An \textbf{M2} merge is feasible whenever $n_{i+1}<N/k$, but performing it at the earliest feasible point need not minimize the overall cost. Delaying the merge preserves a sub-array size close to $u_{\max}$, allowing each additional $\BlocktopkM$ round to reduce the candidate set by a larger factor than a $\BlocktopkS$ round operating with the smaller sub-array size $N/n_{i+1}$. Moreover, \textsf{BootPacked} makes the bootstrapping costs of multi- and single-ciphertext rounds comparable (Section~\ref{sec:bootpacked}), so the larger reduction ratio and reduced round count come at little additional cost.

Delaying the merge past a certain point, however, only accumulates redundant $\BlocktopkM$ rounds: comparable in bootstrapping cost, they remain the heavier operation, so a lighter schedule exists at the same round count. We therefore seek the largest merging threshold that preserves the minimum total round count among PrivTopk schedules. Among merging points with the same round count, this threshold transitions to the single-ciphertext stage as early as possible, avoiding unnecessary multi-ciphertext computation. The following proposition derives this threshold and characterizes the resulting round count.

% \begin{restatable*}{prop}{mergethres}\label{thm:mergethres}
\begin{proposition}[restate=mergethres]\label{thm:mergethres}
Let an initial set of $n_0 > \sqrt N$ elements be packed across $T_0 = n_0 u_0/N \geq 1$ ciphertexts with sub-array size $u_0=u_\text{max} = 2^{\floor{\log \sqrt N}}$. The total round count of $\Privtopk$ is
\[
R = \ceil{\frac{\log(n_0/k)}{\log(u_0/k)}}.
\]
Moreover, the largest threshold $\tau$ (i.e., $n_{i+1} \leq \tau$) for \textbf{M2} merging that achieves this round count is
\[
\tau = \frac{N^{3/4}}{\sqrt k}.
\]
\end{proposition}
\begin{proof}
See Appendix~\ref{app:mergethres}.
\end{proof}

\subsection{Optimizing the Initial Ciphertext Count}\label{sec:reducedsubarraysize}
Proposition~\ref{thm:mergethres} establishes the minimum round count $R$ among \Privtopk schedules with $u_0 = u_{\max}$, together with a merging threshold $\tau$ that attains it. However, the corresponding schedule is not unique. Since $T_0=n_0u_0/N$, different initial sub-array sizes $u_0$ can achieve the same round count with different numbers of ciphertexts, and additional ciphertexts increase the parallel work within each round without further reducing the number of rounds. We therefore use the minimum round count from Proposition~\ref{thm:mergethres} as the primary objective and, among the schedules attaining it, select the one with the smallest sub-array size, denoted $u_0^\dagger$, and the corresponding ciphertext count $T_0^\dagger = n_0 u_0^\dagger/N$. For example, at $n=2^{17}$ and $k=2$, this yields $T_0^\dagger = 32$ rather than the $512$ ciphertexts required at $u_0 = u_{\max}$.
When $u_0 < u_{\max}$, the sub-array size grows across rounds, and it suffices to substitute the following update rule for the \textbf{M1} merge in line~4 of Algorithm~\ref{alg:blocktopkm}:
\begin{equation}\label{eq:usub}
\begin{gathered}
u_{i+1} \leftarrow \min(u_i^2/k,\, u_{\max}), \quad L \leftarrow u_i^2/(k\,u_{i+1}), \\
T_{i+1} \leftarrow T_i/L,
\end{gathered}
\end{equation}
where $k < u_i, u_{i+1} \le u_{\max}$ and $L$ is chosen such that $\tn_{i+1}=N/u_{i+1}$. To find $u_0^\dagger$, we iterate this recurrence for each candidate $u_0$, a power of two with $k < u_0 \le u_{\max}$, and take the smallest one attaining the minimum round count. The merging threshold $\tau$ of Proposition~\ref{thm:mergethres} remains valid over this whole range, so the same criterion applies at every candidate.
%
% \begin{restatable*}{prop}{mergethresg}\label{thm:mergethres_g}
\begin{proposition}[restate=mergethresg]\label{thm:mergethres_g}
Let an initial set of $n_0 > \sqrt N$ elements be packed across $T_0 = n_0 u_0/N \geq 1$ ciphertexts with sub-array size $k < u_0 \leq u_{\max}$, evolving under~\eqref{eq:usub}. Then merging whenever $n_{i+1} \leq \tau = N^{3/4}/\sqrt k$ achieves the minimal total round count.
\end{proposition}
\begin{proof}
See Appendix~\ref{app:proofmergethresg}.
\end{proof}
% Appendix~\ref{app:schedule} gives the resulting schedule-selection procedure and its adaptation to limited parallelism. Section~\ref{exp:topkthreads} evaluates this setting under different levels of parallelism.
Appendix~\ref{app:schedule} gives the resulting schedule-selection procedure, which takes the available parallel capacity as a bound on the initial ciphertext count. Section~\ref{exp:topkthreads} evaluates this setting under different levels of parallelism.

\begin{algorithm}[tb]
\caption{Private Top-$k$ Retrieval Algorithm}\label{alg:unifiedtopk}

\begin{algorithmic}[1]
\REQUIRE Ciphertexts $\CT$ which is the encryption of the input array $\va \in \Z^{n_0}_p$, Number of initial candidates $n_0$, Initial sub-array size $u_0$, Number of top elements to retrieve $k$, Merge criterion $\tau$ 

\ENSURE A ciphertext containing the top-$k$ candidates $\ct_{\text{out}}$.

\PROC $\Privtopk(\{\ct_t\}_{t=0}^{T-1}, n_0, u_0, k, \tau)$ :

\STATE $n\gets n_0$, $u\gets u_0$
\STATE $\CT \gets \{\ct_t\}_{t=0}^{T-1}$
\IF[{multi-ciphertext stage}]{$T > 1$} 
    \WHILE{$n \cdot k/u > \tau$}
        \STATE $\CT, n, u \leftarrow \BlocktopkM(\CT, n, u, k)$ 
        \STATE $T \gets |\CT|$
    \ENDWHILE
    \FOR[{[M2] merge}]{$t=0$ $\TO$ $T-1$ (\textit{in parallel})}
        \STATE $\ct_t \gets \bc_k \cdot \Rankselect(\ct_t, u, \targetvec_{k,u})$     
    \ENDFOR
    \STATE $n \gets n\cdot k/u$, $T\gets 1$
    \STATE $\ct_{\text{single}}, u \gets \Merge(\CT, n, u, k)$    
\ELSE
    \STATE $\ct_{\text{single}}\gets \ct_0$
\ENDIF

\WHILE[{single-ciphertext stage}]{$n> \sqrt{N}$}
    \STATE $\ct_{\text{single}}, n, u \leftarrow \BlocktopkS(\ct_{\text{single}}, n,u, k)$    
\ENDWHILE

\STATE $\ct_{\text{topk}} \leftarrow \Rankselect(\ct_{\text{single}}, n, \targetvec_{k,n})$ \COMMENT{{final stage}}
\STATE \textbf{Return} $\ct_{\text{topk}}$

\end{algorithmic}
\end{algorithm}

\section{Experiments}\label{sec:experiments}

We evaluate \Privtopk from three perspectives: its top-$k$ retrieval performance against existing \CKKS-based sorting and top-$k$ algorithms (Section~\ref{exp:topk}), the impact of its key design choices (Section~\ref{exp:component}), and an end-to-end application to encrypted similarity search (Section~\ref{exp:lsh}).

\subsection{Experimental Setting}\label{sec:expsetting}
\noindent\textbf{Environment.}
Our experiments were conducted on a server with an Intel Xeon 6426Y at 2.5GHz and 512GB RAM, with 128 threads. Our \CKKS implementation is based on the OpenFHE library v1.1.4 \cite{openfhe}, utilizing its RNS variant \cite{rnsckks}.

\noindent\textbf{Baselines.}
We compare \Privtopk against three baselines: (i) the private rank-based sorting algorithm of MEHP~\cite{ckksranksort}, (ii) the tournament-style argmax algorithm of NEXUS~\cite{NEXUS}, and (iii) the top-$k$ algorithm of Engorgio~\cite{engorgio}. Given the limited availability of homomorphic top-$k$ baselines, we compare against the most closely related non-interactive approaches with publicly available implementations, including MEHP and NEXUS despite their original formulations targeting sorting and argmax, respectively. We exclude methods that do not scale to large inputs, such as the TFHE-based methods~\cite{countingsortTFHE,TFHEkNN23}, which lack SIMD packing and report 125.5 and 834 seconds for only 128 and 64 elements, respectively, with runtime growing about 7--10$\times$ per doubling of $n$~\cite{countingsortTFHE}.
% \red{Since MEHP supports full sorting, we implement its top-$k$ variant by truncating the rank-based extraction step, leaving its comparison routines unchanged; the cost is independent of $k$ over the evaluated range, while requiring $2n/\sqrt{N}$ bootstrapping operations for an input of size $n$.} 
Since MEHP targets full sorting rather than top-$k$, we obtain its top-$k$ variant by truncating the rank-based extraction at $k$ entries, leaving its comparison and ranking routines unchanged.
For high-precision evaluation, we compare against Engorgio, as MEHP and NEXUS do not support precision extension (Section~\ref{exp:highprec}). We use the authors' released implementations, modifying only the parameter configurations and input-size support.

\noindent\textbf{\CKKS-RNS Parameters.}
Our implementation uses a polynomial ring of degree $2^{17}$ (providing $N=2^{16}$ slots) and a secret key drawn from a sparse ternary distribution with Hamming weight of 128. We set the logarithms of the scaling factor and ciphertext modulus, $(\log \Delta, \log Q)$, to $(45, 2555)$ for small-sized sorting and $(49,2569)$ for \Privtopk, selecting $\Delta$ to maintain bootstrapping precision. Bootstrapping was performed using the META-BTS technique \cite{metabts} with two iterations. These parameters provide 128-bit security, conforming to the HE standard recommendations in OpenFHE and supported by \cite{implesecurity}.

\noindent\textbf{Implementation Details.} We set the parallel capacity bound to $64$ for our 128-thread environment, following Appendix~\ref{app:schedule}. Section~\ref{exp:topkthreads} analyzes the impact of $T_0$ on runtime. Unless otherwise stated, the input domain is fixed to $\Z_{128}$, and the polynomial parameters for \ESF and \EIF follow the selection of~\cite{Comparison,eif} respectively. High-precision settings use the 4-bit quantization method of Engorgio~\cite{engorgio}. To ensure fair comparison, all algorithms are evaluated in a 128-thread environment. We report the mean and standard deviation over eight runs. 

% The code is available at \url{https://anonymous.4open.science/r/privtopk-6CD7}.

\noindent\textbf{Precision Correctness.} 
All operations in \Privtopk other than the encrypted comparisons, the selection multiplication by the \EIF mask, and bootstrapping are linear maps or plaintext maskings, so correctness depends on these components. The composition parameters of~\cite{Comparison,eif} and the two Meta-BTS iterations~\cite{metabts} are chosen to tolerate the input error during comparison operations; Appendix~\ref{app:precision} gives the full argument. Consistent with this, no decryption failure, incorrect selection, or accumulated value distortion was observed in any configuration reported in this section.

\subsection{Top-$k$ Retrieval Performance}\label{exp:topk}
We compare \Privtopk against the three baselines on top-1 and top-$k$ retrieval, then examine how it scales to higher precision and how it uses memory.

\begin{figure}[t!]
\centering
\includegraphics[trim=30 520 260 10, clip ,width=0.98\linewidth]{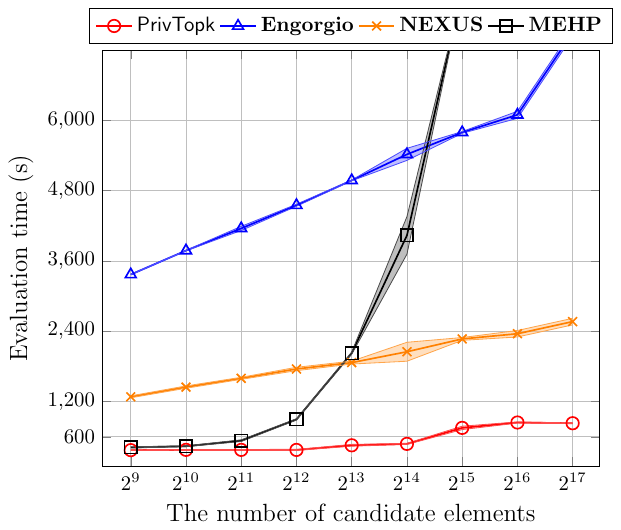}
\caption{Evaluation time comparison for private top-1 retrieval. We compare our algorithm against prior works: MEHP \cite{ckksranksort}, NEXUS \cite{NEXUS}, and Engorgio \cite{engorgio}, where only configurations that complete within the 2-hour time limit are shown.}
\label{fig:graphtop1}
\end{figure}

\begin{figure}[t!]
\centering
\includegraphics[trim=30 540 100 10, clip ,width=0.98\linewidth]{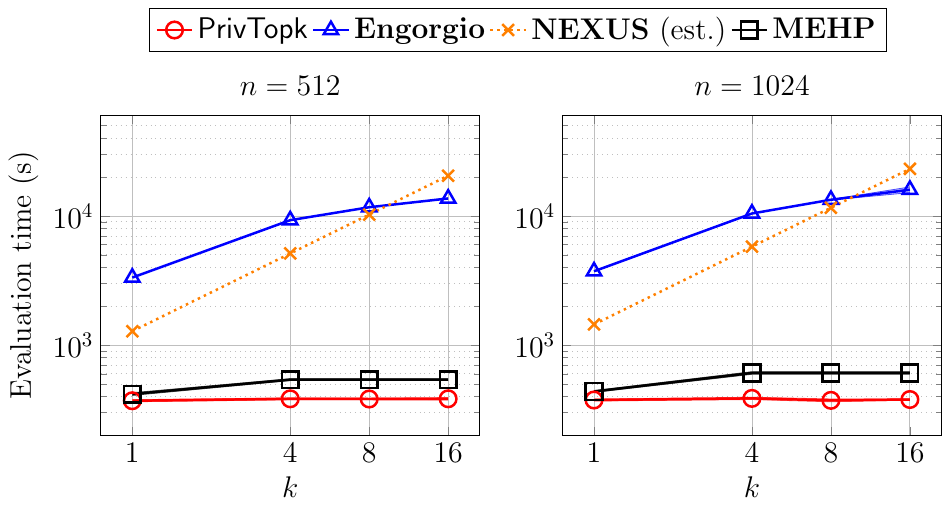}
\caption{Top-$k$ retrieval time at $n=512$ and $n=1024$ under 7-bit precision (log scale). NEXUS supports only top-1; its plotted values are estimated as $k$ times its measured top-1 runtime, corresponding to a cost estimate for a straightforward repeated-argmax extension.}
\label{fig:graphtopk}
\end{figure}

\begin{figure}[t!]
\centering
\includegraphics[trim=30 630 260 10, clip ,width=0.98\linewidth]{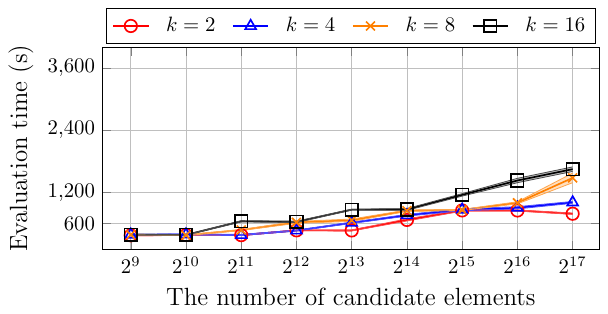}
\caption{Runtime of \Privtopk for top-$k$ retrieval across input sizes $n$ and values of $k$ under 7-bit precision.}
\label{fig:graphscaling}
\end{figure}

% \begin{figure}[!tbh]
% \centering
% \includegraphics[trim=30 520 250 10, clip ,width=0.98\linewidth]{Figure8.pdf}
% \caption{Experimental result of \Privtopk for Top-$2$ Retrieval on $n=2^{17}$. The legend specifies each configuration of a tuple $(T_0,u_0, R_M, R_S)$, where $T_0$ is the number of input ciphertexts, $u_0$ is initial sub-array size, and $R_M$ and $R_S$ denote the number of rounds in $\BlocktopkM$ and $\BlocktopkS$, respectively.}
% \label{fig:graphtop2SIMD}
% \end{figure}

\begin{table*}[!tbh]
\renewcommand{\arraystretch}{1.3}
\caption{Evaluation time (in seconds) for top-$k$ retrieval across $k\in\{1,4,8,16\}$ in $\{7,16,32\}$-bit precision, comparing \Privtopk with Engorgio~\cite{engorgio} at $n=512$ and $n=1024$. Values are mean~$\pm$~standard deviation.}
\label{tab:highprec_topk}
\centering
\begin{threeparttable}
\begin{tabular}{llccccc}
\toprule
\textbf{Precision} & \textbf{Method} & $n$ & $k=1$ & $k=4$ & $k=8$ & $k=16$ \\
\midrule
\multirow{4}{*}{7-bit}
 & \multirow{2}{*}{\Privtopk}
   & 512  & $371.37 \pm 6.85$  & $384.27 \pm 6.53$  & $383.09 \pm 5.59$  & $384.45 \pm 8.51$ \\
 & & 1024 & $376.25 \pm 6.56$  & $387.35 \pm 7.83$  & $373.97 \pm 9.35$  & $379.64 \pm 4.12$ \\
\cmidrule(l){2-7}
 & \multirow{2}{*}{\textbf{Engorgio}~\cite{engorgio}}
   & 512  & $3336.38 \pm 15.05$ & $9280.41 \pm 18.96$  & $11686.00 \pm 23.03$ & $13666.90 \pm 49.37$ \\
 & & 1024 & $3732.66 \pm 24.70$ & $10453.30 \pm 29.56$ & $13354.70 \pm 62.59$ & $15973.60 \pm 798.38$ \\
\midrule
\multirow{4}{*}{16-bit}
 & \multirow{2}{*}{\Privtopk}
& 512 & $477.4 \pm 11.5$ & $492.3 \pm 10.2$ & $501.6 \pm 8.1$ & $493.6 \pm 10.0$ \\
& & 1024  & $739.6 \pm 13.4$ & $741.4 \pm 11.3$ & $749.4 \pm 8.6$ & $754.2 \pm 9.8$  \\
 &\multirow{2}{*}{\textbf{Engorgio}~\cite{engorgio} \tnote{a}}
& 512  & $6079.14 \pm 184.84$ & $15685.34 \pm 11.01$ & $19679.53 \pm 104.11$ & $22872.06 \pm 28.08$ \\
 & & 1024 & $8669.76 \pm 28.37$ & $17886.23 \pm 224.70$ & $22654.61 \pm 32.53$ & $26464.43 \pm 4.85$ \\
\midrule
\multirow{2}{*}{32-bit}
 & \multirow{2}{*}{\Privtopk}
   & 512  & $480.23 \pm 10.00$ & $492.20 \pm 9.00$ & $504.84 \pm 6.94$ & $494.28 \pm 6.69$ \\
 & & 1024 & $749.95 \pm 12.02$ & $748.70 \pm 8.94$ & $751.37 \pm 7.69$ & $763.55 \pm 8.31$ \\
\bottomrule
\end{tabular}
\begin{tablenotes}\footnotesize
\item[a] To avoid decoding failures, we raise the scaling factor to 59 bits, matching the original parameterization. Given the substantial evaluation cost, we report 4 runs per $(n, k)$ configuration.
% \item[b] Engorgio at 32-bit precision is omitted: under the original 59-bit scaling factor the four-limb comparison exceeds the available multiplicative depth, while smaller scaling factors (49--56 bits) permit execution but yield decoding failures for $k \geq 2$ due to low accuracy of Chebyshev approximation they adopted. The original work evaluates its quantized ordering only up to 16-bit precision.
\end{tablenotes}
\end{threeparttable}
\end{table*}

\subsubsection{Top-$1$ Retrieval}\label{exp:top1}
Figure~\ref{fig:graphtop1} compares the top-$1$ retrieval time as the input size $n$ increases. \Privtopk consistently outperforms all three baselines and scales to the largest evaluated input of $n=2^{17}$. Compared with NEXUS~\cite{NEXUS}, \Privtopk achieves a 2.8–4.7$\times$ speedup across the evaluated input sizes. This advantage stems from the larger per-round reduction factor enabled by SIMD comparisons over large sub-arrays, whereas the tournament structure of NEXUS reduces the candidate set by at most half per round. MEHP~\cite{ckksranksort} remains competitive at smaller input sizes, but its runtime increases rapidly with $n$ as the comparison matrix requires a quadratically growing number of ciphertexts. Engorgio~\cite{engorgio} incurs substantially higher evaluation time throughout the measured range due to the depth of its sorting circuit. For both methods, larger input configurations eventually exceed the two-hour execution limit. These results reflect the complementary scalability bottlenecks discussed in Section~\ref{sec:intro}: ciphertext growth in comparison-matrix approaches and accumulated depth in iterative tournament and sorting-network approaches. By bounding both, \Privtopk maintains substantially lower evaluation time as the input size increases.
% We present the experimental results of top-$1$ and top-$k$ retrieval in Figures~\ref{fig:graphtop1} and~\ref{fig:graph}, respectively, to demonstrate the scalability and efficiency of \Privtopk in comparison with baseline methods. 

% For top-1 retrieval, \Privtopk consistently outperforms all baselines, achieving a 2.66–4.68$\times$ runtime improvement over NEXUS~\cite{NEXUS}. The advantage stems from a higher per-round reduction ratio enabled by large SIMD comparisons, surpassing the at-most-half reduction of tournament-based NEXUS. Bitonic sorting in Engorgio~\cite{engorgio} suffers high cost expansion from its substantial circuit depth. While the matrix-comparison approach MEHP~\cite{ckksranksort} requires only shallow depth, its quadratically growing ciphertext count drives cost up rapidly, leaving it competitive only at small scales (up to $n = 2^{11}$). \Privtopk maintains both low round complexity and small ciphertext count across baselines, offering consistent scalability.

\subsubsection{Top-$k$ Retrieval}\label{sec:topkandhighprec}
Figure~\ref{fig:graphtopk} reports how the retrieval time varies with $k$ at $n=512$ and $n=1024$; larger sizes are impractical to measure for Engorgio, whose runtime already reaches several hours at these settings. Since NEXUS natively supports only top-1, we do not treat it as an implemented top-$k$ baseline. For reference, Figure~\ref{fig:graphtopk} plots $k$ times its measured top-1 runtime, which omits the additional cost of suppressing previously selected elements.
The methods separate into two groups. \Privtopk and MEHP are both relatively flat in $k$, as both compute a full rank vector independently of $k$. \Privtopk executes the same two \Rankselect rounds for every evaluated $k$, with runtime varying by at most $1.04\times$ its $k=1$ cost. MEHP’s top-$k$ runtime is $1.3$–$1.4\times$ its top-1 runtime due primarily to additional bootstrapping. While top-1 can pack intermediate states to require only two bootstrappings, top-$k$ operates on rank vectors distributed across $n/\sqrt{N}$ ciphertexts, each requiring two refreshes during the tie-breaking phase. The resulting $2n/\sqrt{N}$ bootstrappings cause the top-1/top-$k$ runtime gap to increase with $n$.
Engorgio and a straightforward repeated-argmax extension of NEXUS instead grow with $k$ by construction, as the bitonic network and the tournament argmax each repeat their selection stage per extracted element. At $n=1024$, the advantage of \Privtopk over Engorgio widens from $9.9\times$ at $k=1$ to $42.1\times$ at $k=16$.
MEHP is competitive at small $n$ but does not scale, since its comparison matrix occupies approximately $n^2/2N$ ciphertexts and thus grows quadratically with the input size (Figure~\ref{fig:graphtop1}). \Privtopk is flat in $k$ and scalable in $n$ at the same time: Figure~\ref{fig:graphscaling} reports its runtime for $n=2^9$--$2^{17}$ across all evaluated $k$, where a $256\times$ increase in input size raises the runtime by at most $4.62\times$.

% For top-$k$ retrieval, we evaluated the performance for $k$ ranging from 2 to 16 and the input size ranging from $n=2^9, \ldots, 2^{17}$, illustrating how runtime scales with increasing $k$ or $n$. 
% \Privtopk exhibits only a gradual increase in the number of rounds and requires no more than 8 bootstrapping operations across all experiments, two per reduction round under our parameter setting.
% In contrast, Engorgio incurs substantial multiplicative depth and thus suffers from severe performance degradation. Even at the smallest scale ($k=2, n=2^9$), it requires 6540.86 seconds. The runtime becomes prohibitive for slightly larger parameters, exceeding two hours (7260.72 seconds) for just $k=2, n=2^{10}$. Consequently, only the smallest-scale result appears in Figure~\ref{fig:graph}, as all other configurations surpassed the time limit. Furthermore, while Engorgio shows a 1.94$\times$ slowdown for $n=2^9$, \Privtopk increases by less than one second over the same range, highlighting its robust efficiency regarding $k$. 

\subsubsection{High-Precision Retrieval}\label{exp:highprec}
We evaluate top-$k$ retrieval at 16- and 32-bit precision using the segmented comparison of Appendix~\ref{app:highprec}, and compare against Engorgio, the only baseline providing precision extension (Section~\ref{sec:expsetting}). Engorgio is reported at 16-bit only. Under our 128-bit-secure CKKS parameterization, its required 59-bit scaling factor leaves insufficient multiplicative-depth budget for the 32-bit configuration. We therefore do not report a 32-bit Engorgio result; this is a limitation of the evaluated parameter configuration rather than of Engorgio’s precision-extension mechanism itself. Table~\ref{tab:highprec_topk} reports the results at $n \in \{512, 1024\}$.

\begin{figure}[t]
\centering
\includegraphics[trim=30 620 260 10, clip ,width=0.9\linewidth]{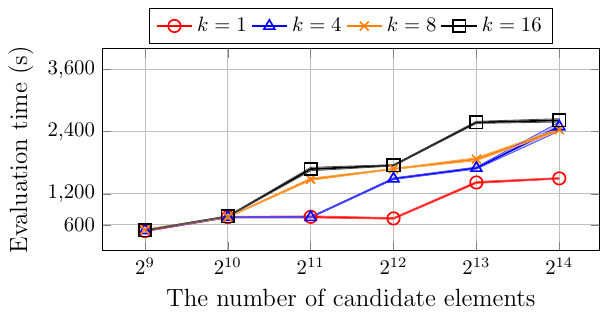}
\caption{Runtime comparison for 32-bit precision \Privtopk under 4-bit quantization, across various $n$ and $k$.}
\label{fig:graph32bit}
\end{figure}

Extending \Privtopk from its 7-bit baseline to 32-bit incurs an overhead of $1.3\times$ at $n=512$ and $2.0\times$ at $n=1024$ across all $k$ (Figure~\ref{fig:graph32bit}). 
This overhead primarily results from adopting segmented comparison, rather than from the number of segments: the cost of the multi-segment $\ESF$ remains nearly constant with the segment count, and $\textsf{BootPacked}$ (Section~\ref{sec:bootpacked}) refreshes all segments jointly without increasing the number of bootstrapping operations. Consequently, the evaluation times at 16-bit and 32-bit precision differ by less than 1.4\%.
% The 16-bit and 32-bit costs differ by under 2\%: \red{increasing the precision doubles the segment count, but the sparse intermediate states of all segments are packed before refresh, so the bootstrapping count remains unchanged, and only the per-segment linear work grows.} 
Engorgio at 16-bit, in contrast, is $11.7$--$46.3\times$ slower than \Privtopk and $1.7$--$2.3\times$ slower than its own 7-bit version, with costs that grow substantially faster in both $k$ and $n$. Most of this growth stems from its per-segment bootstrapping, which \Privtopk avoids through $\textsf{BootPacked}$ (Section~\ref{sec:bootpacked}). At the largest common configuration $(n=1024, k=16)$, \Privtopk finishes in $\sim 12.6$~minutes versus $\sim 7.4$~hours for Engorgio.
Figure~\ref{fig:graph32bit} further evaluates \Privtopk at 32-bit precision over $n=2^9$--$2^{14}$ and $k\in\{1,4,8,16\}$. The runtime remains below approximately 45 mins across all evaluated configurations, showing that \Privtopk retains its scalability over both $n$ and $k$ at higher precision.

\begin{figure}[!tbh]
\centering
\includegraphics[trim=30 520 230 10, clip ,width=0.98\linewidth]{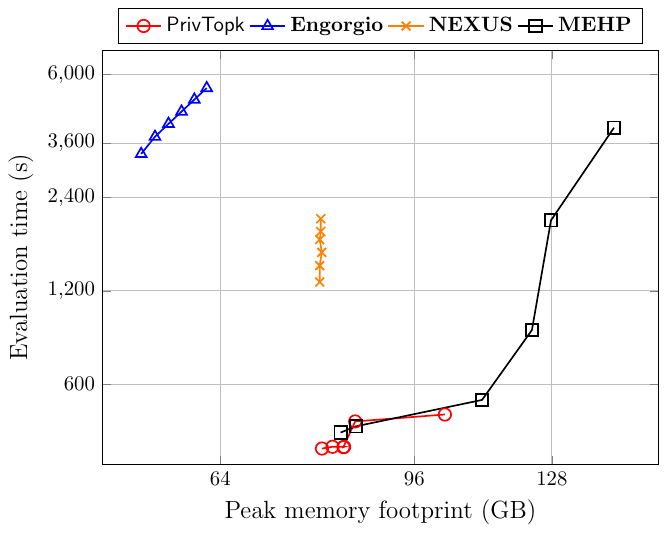}
\caption{Peak memory footprint versus evaluation time for top-$1$ retrieval as the input size increases from $n=2^9$ to $2^{14}$. We compare \Privtopk with MEHP~\cite{ckksranksort}, NEXUS~\cite{NEXUS}, and Engorgio~\cite{engorgio}. Both axes are shown on a logarithmic scale.}
\label{fig:memory}
\end{figure}

\subsubsection{Memory--Runtime Trade-off}\label{exp:memory}
Figure~\ref{fig:memory} plots evaluation time as a function of peak memory consumption as $n$ grows. Engorgio and NEXUS maintain nearly constant memory footprints, at approximately 54--62~GB and 79~GB, respectively, but their evaluation times increase substantially with $n$. Their compact ciphertext representations limit memory growth, but the resulting computation requires greater multiplicative depth and provides less opportunity for parallel execution.
MEHP exhibits a different scaling behavior. Its comparison-matrix construction increases the number of ciphertexts with the input size, causing both memory consumption and evaluation time to grow rapidly. On our server, this limits MEHP to 64 simultaneous comparison ciphertexts, whereas \Privtopk sustains 128 under identical parameters; at $n=2^{14}$, a round computes roughly $2{,}000$ comparisons, so MEHP must process them in multiple batches. The resulting loss of parallelism contributes to the sharp increase in evaluation time observed at larger $n$.

\Privtopk instead controls ciphertext growth while exploiting ciphertext-level parallelism to reduce the number of sequential \Rankselect rounds. Its peak memory footprint increases moderately with $n$, from approximately 79 to 102~GB over the measured range, while its evaluation time remains substantially lower than those of the baselines. This behavior follows from the schedule design of Section~\ref{sec:reducedsubarraysize}, which selects the smallest ciphertext count among schedules attaining the minimum round count. At $n=2^{14}$, \Privtopk is strictly better than MEHP on both axes: $8.4\times$ faster while using only $0.7\times$ its peak memory. Against the depth-bound baselines it trades memory for time, running $4.3\times$ faster than NEXUS at $1.3\times$ its peak memory and $11.3\times$ faster than Engorgio at $1.6\times$ its peak memory.

\begin{table*}[!tbh]
\renewcommand{\arraystretch}{1.3}
\caption{Evaluation time (in seconds) of \Rankselect versus MEHP~\cite{ckksranksort} on small arrays ($n=8$ to $256$).} 
\label{tab:expsort}
% \vskip 0.15in
\centering
\begin{threeparttable}
% \begin{tabular}{c|c|c|c|c|c|c}
\begin{tabular}{ccccccc}
\toprule
\bfseries $n$  & 8 & 16 & 32 & 64 & 128 & 256 
\\
\hline\hline
\Rankselect  & $49.37\pm1.78$ & $53.64\pm 1.70$ & $56.23\pm1.18$ & $61.41\pm 1.34$ & $66.31\pm1.29$ & $67.63\pm2.06$ \\
\hline
\textbf{MEHP} \cite{ckksranksort} & $57.48\pm1.27$ & $ 63.40\pm1.16$ & $70.20\pm1.07$ & $74.76\pm 1.10$ & $81.60\pm 1.96$ & $87.48\pm 2.06$  \\
\bottomrule
\end{tabular}
\end{threeparttable}
\end{table*}

\begin{table*}[!tbh]
\renewcommand{\arraystretch}{1.2}
\caption{Evaluation time (in seconds) and peak memory (in GB) of a single \textbf{M2} merge round under the batched and per-ciphertext bootstrapping strategies, across the number of input ciphertexts $T$, at $u=256$, $k=1$, and $n=256T$. \emph{Other} denotes the round excluding bootstrapping. Runtimes are mean $\pm$ standard deviation.}
\label{tab:bootabl}
\centering
\footnotesize
\setlength{\tabcolsep}{3pt}
\begin{tabular}{llccccc}
\toprule
& $T$ & 4 & 8 & 16 & 32 & 64 \\
\midrule
\multirow{2}{*}{Bootstrapping (s)}
 & Batched        & $139.89\pm5.61$ & $138.83\pm6.72$ & $126.70\pm4.73$ & $123.58\pm6.35$ & $130.08\pm6.87$ \\
 & Per-ciphertext & $395.77\pm8.43$ & $414.35\pm10.03$ & $469.55\pm15.72$ & $582.02\pm30.19$ & $896.51\pm34.62$ \\
\midrule
\multirow{2}{*}{Other (s)}
 & Batched        & $175.01\pm0.88$ & $178.49\pm2.42$ & $184.05\pm1.72$ & $210.53\pm3.25$ & $302.57\pm5.16$ \\
 & Per-ciphertext & $172.21\pm1.61$ & $179.82\pm3.12$ & $184.97\pm2.30$ & $213.01\pm3.84$ & $299.67\pm5.41$ \\
\midrule
\multirow{2}{*}{Total (s)}
 & Batched        & $314.89\pm5.10$ & $317.32\pm6.87$ & $310.75\pm3.86$ & $334.11\pm6.85$ & $432.65\pm8.90$ \\
 & Per-ciphertext & $567.98\pm8.58$ & $594.17\pm11.61$ & $654.52\pm15.38$ & $795.03\pm25.55$ & $1196.19\pm31.03$ \\
\midrule
\multirow{2}{*}{Peak memory (GB)}
 & Batched        & $87.60$ & $92.71$ & $104.75$ & $139.65$ & $233.46$ \\
 & Per-ciphertext & $97.58$ & $113.08$ & $144.07$ & $216.26$ & $392.36$ \\
\bottomrule
\end{tabular}
\end{table*}			

\subsection{Analysis of Design Choices}\label{exp:component}
We now isolate the contribution of each component: the rank-selection primitive of Section~\ref{sec:rankselect}, the packed bootstrapping of Section~\ref{sec:bootpacked}, and the schedule selection of Section~\ref{sec:reducedsubarraysize}.

\subsubsection{Rank-Based Selection}\label{exp:sorting}
We compare \Rankselect with MEHP~\cite{ckksranksort} on small arrays to evaluate the combined effect of our two modifications to rank-based selection: the equality-test substitution and plaintext-offset tie-breaking. When the input fits within a single ciphertext ($n \leq \sqrt{N}$), both methods compute the full encrypted rank vector independently of $k$, so a single measurement characterizes top-$k$ retrieval for every $k \leq n$. We therefore evaluate the rank-selection cost directly over $n=8$--$256$, all satisfying $n \leq \sqrt{N}=2^8$. We set the depth budget to 55 so that neither method requires bootstrapping, thereby isolating the cost of the rank-based selection itself. As shown in Table~\ref{tab:expsort}, \Rankselect consistently outperforms MEHP, with the margin generally increasing with $n$.

% \begin{table*}[!tbh]
% \renewcommand{\arraystretch}{1.3}
% \caption{Per-metric breakdown of a single \textbf{M2} merge round with and without \textsf{BootPacked}~aggregation across initial ciphertext counts $T$. Fixed $u=256$, $k=1$, $n=256\cdot T$; each entry averaged over 8 iterations.}
% \label{tab:bootabl}
% \centering
% \begin{threeparttable}
% \begin{tabular}{lccccc}
% \toprule
% \bfseries $T$ & 4 & 8 & 16 & 32 & 64
% \\
% \hline\hline
% \multicolumn{6}{l}{with \textsf{BootPacked}} \\
% \hline
% Total      & $314.89\pm5.10$ & $317.32\pm6.87$ & $310.75\pm3.86$ & $334.11\pm6.85$ & $432.65\pm8.90$ \\
% Bootstrapping        & $139.89\pm5.61$ & $138.83\pm6.72$ & $126.70\pm4.73$ & $123.58\pm6.35$ & $130.08\pm6.87$ \\
% \Rankselect & $173.44\pm0.91$ & $176.92\pm2.41$ & $182.16\pm1.71$ & $208.22\pm3.29$ & $298.63\pm5.14$ \\
% Peak (GB)         & $87.60$         & $92.71$         & $104.75$        & $139.65$        & $233.46$        \\
% \hline
% \multicolumn{6}{l}{without \textsf{BootPacked}} \\
% \hline
% Total      & $567.98\pm8.58$   & $594.17\pm11.61$  & $654.52\pm15.38$ & $795.03\pm25.55$ & $1196.19 \pm 31.03$ \\
% Bootstrapping       & $395.77\pm8.43$   & $414.35\pm10.03$  & $469.55\pm15.72$ & $582.02\pm30.19$ &  $896.51 \pm 34.62$ \\
% \Rankselect & $170.80\pm1.57$ & $177.91\pm3.15$ & $181.85\pm2.48$ & $207.69\pm3.65$ & $289.35\pm5.21$ \\
% Peak (GB)         & $97.58$         & $113.08$        & $144.07$        & $216.26$        & $392.36$        \\
% \bottomrule
% \end{tabular}
% \end{threeparttable}
% \end{table*}

\begin{table}[!tbh]
\renewcommand{\arraystretch}{1.2}
\caption{Evaluation time (in seconds) for top-2 retrieval on $n=2^{17}$ under varying thread counts $P$. Rounds gives the total number of reduction rounds. Values are mean~$\pm$~standard deviation.}
\label{tab:graphtop2SIMD}
\centering
\setlength{\tabcolsep}{3pt}
\begin{tabular}{ccccc}
\toprule
$T_0$ & Rounds & $P=1$ & $P=16$ & $P=128$ \\
\midrule
8  & 5 & $2696.07 \pm 74.50$ & $1419.63 \pm 14.18$ & $1310.21 \pm 20.56$ \\
16 & 4 & $\mathbf{2653.22 \pm 22.65}$ & $1141.91 \pm 11.29$ & $1153.74 \pm 14.32$ \\
32 & 3 & $3514.58 \pm 9.71$ & $\mathbf{1041.36 \pm 29.45}$ & $\mathbf{788.70 \pm 12.86}$ \\
64 & 3 & $5217.72 \pm 5.99$ & $1412.84 \pm 31.59$ & $916.06 \pm 7.34$ \\
\bottomrule
\end{tabular}
\end{table}

\begin{table*}[t]
\centering
\caption{Evaluation time (in seconds) of encrypted similarity retrieval via LSH on the SIFT10K benchmark across $k\in\{1,2,4,8,16\}$, reporting end-to-end runtime of \Privtopk including the encrypted score-calculation phase.}
\label{tab:lsh_sift10k}
\begin{tabular}{lccccc}
\toprule
 & $k=1$ & $k=2$ & $k=4$ & $k=8$ & $k=16$ \\
\midrule
Score computation & 26.98$\pm0.91$ & 32.52$\pm2.78$ & 25.42$\pm 1.42$ & 26.13$\pm0.85$ & 25.37$\pm 0.86$ \\
Total             & 664.03$\pm12.97$ & 739.93$\pm8.17$ & 755.46$\pm10.20$ & 838.33$\pm 10.76$ & 1023.97$\pm 12.88$ \\
\bottomrule
\end{tabular}
\end{table*}

\subsubsection{Packed Bootstrapping}\label{sec:bootabl}
We evaluate the effectiveness of \textsf{BootPacked} through a single \textbf{M2} round (parallel \Rankselect followed by Merge) over $T$ input ciphertexts, the point at which the multiple ciphertexts are refreshed together. We compare two bootstrapping strategies: the \emph{batched} one invokes \textsf{BootPacked} between \Rankvec and the equality test, packing the $T$ intermediate states into a single bootstrapping operation, while the \emph{per-ciphertext} one bootstraps them individually. We fix $u = 256$, $k = 1$, and $n = 256T$, so each configuration merges $T$ ciphertexts into one within a single round; the rest of the pipeline is skipped. 

Table~\ref{tab:bootabl} shows that \textsf{BootPacked} improves the refresh cost increasingly well as $T$ grows. Since $u=256$ and $T\le64$, it reduces the number of bootstrapping operations from $T$ to $\lceil T/u\rceil=1$ throughout the evaluated range, so the batched bootstrapping time remains nearly constant at approximately 130 seconds while the per-ciphertext cost increases from 395.8 to 896.5 seconds. The ratio of per-ciphertext to batched bootstrapping time therefore increases with $T$, from $2.83\times$ at $T=4$ to $6.89\times$ at $T=64$. Since the non-bootstrapping cost is unchanged between the two strategies, the increase of the total runtime ratio with $T$ ($1.80\times$ to $2.76\times$) derives from the bootstrapping time gap. \textsf{BootPacked} also reduces peak memory: the per-ciphertext strategy uses $1.11\times$ to $1.68\times$ more memory as $T$ increases from 4 to 64.
The reduction in bootstrapping time is smaller than the $T$-fold reduction in operation count: the per-ciphertext cost exceeds the batched cost by $2.83\times$ at $T=4$, and increases by only $2.27\times$ as $T$ grows $16\times$ from 4 to 64. This sublinear growth arises because each bootstrapping operation is itself highly parallel, so even a few concurrent operations saturate the available cores.

\subsubsection{Effect of the Initial Ciphertext Count}\label{exp:topkthreads}
We evaluate the schedule selection of Section~\ref{sec:reducedsubarraysize} for top-$2$ retrieval over $n=2^{17}$ candidates by varying the number of threads $P\in\{1,16,128\}$ and the initial ciphertext count $T_0$. To isolate the effect of the schedule, we evaluate each $T_0$ independently rather than using the configuration selected by the procedure. We vary $T_0$ from 8 to 64; $T_0=8$ is the minimum ciphertext count that accommodates all $2^{17}$ input elements under the constraint $u_0>k$. Table~\ref{tab:graphtop2SIMD} summarizes the results.

With sufficient parallelism, fewer reduction rounds translate into lower runtime. At $P=128$, the five- and four-round configurations require 1310 and 1154 seconds, while the best three-round configuration requires 789 seconds, consistent with the round minimizing rationale of Section~\ref{sec:topk}.\footnote{These counts decompose as $(R_M, R_S) = (2,1)$ for $T_0=8$, $(1,1)$ for $T_0=16$, and $(1,0)$ for both three-round schedules, with the \textbf{M2} merge and the final \Rankselect common to all.} Increasing $T_0$ can reduce the number of rounds, but the minimum round count alone does not determine the schedule: $T_0=32$ and $T_0=64$ both attain three rounds, yet $T_0=32$ is faster at $P=128$, since ciphertexts beyond what the round count requires add per-round work without reducing sequential depth.
As the number of threads decreases, the cost of processing additional ciphertexts becomes more pronounced because less of the ciphertext-level work can be executed concurrently. Accordingly, the single-threaded setting shows the greatest runtime variation across schedules, with the lowest mean runtime observed at $T_0=16$.

These results support the schedule criterion of Section~\ref{sec:reducedsubarraysize}: with sufficient parallel capacity, the selected configuration $T_0=32$ is the fastest measured configuration at both $P=16$ and $P=128$. Under severely limited parallelism ($P=1$), the round count no longer governs the runtime and the total operation count dominates instead; this regime falls outside the cost model of Section~\ref{sec:topk}, which assumes sufficient parallelism.

% \begin{table*}[!tbh]
% \renewcommand{\arraystretch}{1.3}
% \caption{Evaluation time (in seconds) of a single \textbf{M2} merge round with and without \textsf{BootPacked}~aggregation across initial ciphertext counts $T$. Fixed $u_0=256$, $k=1$, $n=256\cdot T$; each entry averaged over 8 iterations.} 
% \label{tab:expbootabl}
% % \vskip 0.15in
% \centering
% \begin{threeparttable}
% \begin{tabular}{ccccc}
% \toprule
% \bfseries $T$  & 4 & 8 & 16 & 32 
% \\
% \hline\hline
% w/ \textsf{BootPacked}  & $319.39\pm5.37$ & $313.52\pm6.57$ & $311.70\pm3.30$ & $360.35\pm6.08$ \\
% \hline
% w/o \textsf{BootPacked} & $557.29\pm12.36$ & $586.04\pm9.20$ & $660.08\pm28.63$ & $-$\tnote{*} \\
% \bottomrule
% \end{tabular}
% \begin{tablenotes}[flushleft]
% \small
% \item[*] Infeasible: projected peak RSS exceeds server RAM (503 GB) at $T=32$ with per-ciphertext bootstrapping.
% \end{tablenotes}
% \end{threeparttable}
% \end{table*}

\subsection{Application: Encrypted Similarity Search}\label{exp:lsh}
We instantiate \Privtopk in an encrypted similarity-search pipeline that protects the client's query. The server holds a database of $n$ locality-sensitive hash (LSH) codes in plaintext, while the client submits its query in encrypted form. The query and the resulting similarity scores remain encrypted throughout evaluation. The client sends one ciphertext containing its query code and receives one ciphertext containing the encrypted indices of the $k$ nearest database entries, after a one-time transfer of the evaluation key.

We evaluate the pipeline on the SIFT10K benchmark~\cite{Jegou11}, using $n=10{,}000$ database vectors and eight distinct queries from its query set, with one query evaluated in each run.  Each 128-dimensional SIFT descriptor~\cite{SIFT10k} is encoded as a 128-bit Simhash code~\cite{simhash}, with its bits packed into separate ciphertext slots. The server homomorphically computes the Hamming distance $\sum_{i=0}^{127}(x_i-y_i)^2$, producing an integer score in $[0,128]_{\Z}$ for each database entry, and passes the encrypted scores to \Privtopk; the \Privtopk stage itself is independent of the similarity metric and can operate on integer-valued scores produced by other encrypted similarity computations. Because the application returns database indices rather than similarity scores, the rank masks of Section~\ref{sec:reorder} are applied to the associated encrypted indices recursively across sub-arrays. The 14-bit indices are represented by two 7-bit segments so that each segment remains within the bootstrapping-precision budget.

Across eight runs with distinct queries, the encrypted pipeline returned entries whose distances matched those of the corresponding plaintext LSH-based search in every trial. Because 128-bit Hamming distances take only 129 possible values, ties at the $k$-th distance occur frequently for $n=10{,}000$; indices sharing the same boundary distance are therefore treated as equivalent retrieval outcomes. Table~\ref{tab:lsh_sift10k} reports the end-to-end runtime for $k\in\{1,2,4,8,16\}$, together with the encrypted score-computation time, which averages 27.28 seconds across the five configurations.

\section{Related Work} \label{app:relatedworks}
Since few prior works focus exclusively on top-$k$, we provide a broader overview of non-interactive FHE algorithms for sorting, top-$k$, $k$-nearest neighbors (\knn), and argmax.

FHE-based algorithms have been built upon several representative schemes, including CKKS~\cite{cheon2017homomorphic}, LTV~\cite{LTV}, TFHE~\cite{tfhe20}, BGV~\cite{bgv14}, and BFV~\cite{FV12}.
Among these, CKKS is often preferred for ML applications due to its SIMD throughput and large slot capacity.

FHE-based algorithms have employed diverse design strategies, each exhibiting different trade-offs in circuit depth and required ciphertext count. Merge-sort-based approaches~\cite{kwaysorting, TFHEkNN23} recursively compose small-sized sorters, while bitonic-sort-based methods~\cite{engorgio, BitonicCheby} construct sorting networks by progressively merging sequences at increasing scales. However, both approaches suffer from high multiplicative depth, especially in leveled schemes such as CKKS, where frequent bootstrapping becomes necessary.
Among these works, Engorgio~\cite{engorgio} demonstrated the capability of large-scale top-$k$ and sorting operations, with unlimited precision expansion.

Another common paradigm is the comparison-matrix-based approach~\cite{bitwiseRankSort, BGVsort21, wordlevelsorting, TFHEkNN21, TFHEkNN22}, which computes ranks via pairwise comparisons, incurring $O(n^2)$ comparison operations. Our method, along with private sorting approaches~\cite{ckksranksort, ckkssortingimproved}, adopts this paradigm but substantially reduces the number of encrypted operations to approximately $n^2/N$ through SIMD-enabled comparisons. However, when $n^2 > N$ at large scales, the matrix spans multiple ciphertexts and the ciphertext count grows quadratically with $n$, limiting scalability.

In addition, application-specific algorithms have emerged for top-$k$, \knn, and argmax/maximum/minimum element retrieval. Although top-$k$ and related selection tasks can be implemented by performing full sorting followed by truncation, some works introduce more efficient alternatives. 
For example, \cite{countingsortTFHE} uses a tournament-style top-$k$ retrieval to minimize depth. For argmax, NEXUS \cite{NEXUS} outperforms Phoenix~\cite{pheonix} across scales, leveraging a tournament selection method for its logarithmic depth and efficient SIMD comparisons, notably processing a Llama-3-8B \cite{dubey2024llama} output layer with 128,256 candidates.

\section{Conclusion}\label{sec:conclusion}

In this study, we propose PrivTopk, a private top-$k$ retrieval algorithm to simultaneously bound ciphertext count and multiplicative depth, closing the gap between matrix-based and tournament-based prior work. Our design leverages the SIMD capabilities of the CKKS scheme and is optimized for multi-threaded environments. Parameters are selected by the theoretical analysis under round minimizing rationale, and extensive experiments validate our performance model under sufficient parallelism, demonstrating strong scalability in practice. Our approach provides the scalable top-$k$ primitive required by argmax and top-$k$ layers in privacy-preserving machine learning, supporting large input sizes for the evaluated values of $k$; potential applications include $k$-NN search and multi-class classification.

\bibliographystyle{ACM-Reference-Format}
\bibliography{references}

@inproceedings{cheon2017homomorphic,
  author       = {Jung Hee Cheon and
                  Andrey Kim and
                  Miran Kim and
                  Yong Soo Song},
  title        = {Homomorphic Encryption for Arithmetic of Approximate Numbers},
  booktitle    = {{ASIACRYPT} {(1)}},
  volume       = {10624},
  pages        = {409--437},
  publisher    = {Springer},
  year         = {2017}
}

@inproceedings{cheon2018bootstrapping,
  author       = {Jung Hee Cheon and
                  Kyoohyung Han and
                  Andrey Kim and
                  Miran Kim and
                  Yongsoo Song},
  title        = {Bootstrapping for Approximate Homomorphic Encryption},
  booktitle    = {{EUROCRYPT} {(1)}},
  series       = {Lecture Notes in Computer Science},
  volume       = {10820},
  pages        = {360--384},
  publisher    = {Springer},
  year         = {2018}
}

@inproceedings{gentry2009fully,
  author       = {Craig Gentry},
  title        = {Fully homomorphic encryption using ideal lattices},
  booktitle    = {{STOC}},
  pages        = {169--178},
  publisher    = {{ACM}},
  year         = {2009}
}

@inproceedings{Comparison,
  author       = {Jung Hee Cheon and
                  Dongwoo Kim and
                  Duhyeong Kim},
  title        = {Efficient Homomorphic Comparison Methods with Optimal Complexity},
  booktitle    = {{ASIACRYPT} {(2)}},
  series       = {Lecture Notes in Computer Science},
  volume       = {12492},
  pages        = {221--256},
  publisher    = {Springer},
  year         = {2020}
}

@article{FV12,
  author       = {Junfeng Fan and
                  Frederik Vercauteren},
  title        = {Somewhat Practical Fully Homomorphic Encryption},
  journal      = {{IACR} Cryptol. ePrint Arch.},
  pages        = {144},
  year         = {2012}
}

@article{bgv14,
  author       = {Zvika Brakerski and
                  Craig Gentry and
                  Vinod Vaikuntanathan},
  title        = {(Leveled) Fully Homomorphic Encryption without Bootstrapping},
  journal      = {{ACM} Trans. Comput. Theory},
  volume       = {6},
  number       = {3},
  pages        = {13:1--13:36},
  year         = {2014}
}

@article{tfhe20,
  author       = {Ilaria Chillotti and
                  Nicolas Gama and
                  Mariya Georgieva and
                  Malika Izabach{\`{e}}ne},
  title        = {{TFHE:} Fast Fully Homomorphic Encryption Over the Torus},
  journal      = {J. Cryptol.},
  volume       = {33},
  number       = {1},
  pages        = {34--91},
  year         = {2020}
}

@inproceedings{openfhe,
  author       = {Ahmad Al Badawi and
                  Jack Bates and
                  Fl{\'{a}}vio Bergamaschi and
                  David Bruce Cousins and
                  Saroja Erabelli and
                  Nicholas Genise and
                  Shai Halevi and
                  Hamish Hunt and
                  Andrey Kim and
                  Yongwoo Lee and
                  Zeyu Liu and
                  Daniele Micciancio and
                  Ian Quah and
                  Yuriy Polyakov and
                  R. V. Saraswathy and
                  Kurt Rohloff and
                  Jonathan Saylor and
                  Dmitriy Suponitsky and
                  Matthew Triplett and
                  Vinod Vaikuntanathan and
                  Vincent Zucca},
  title        = {OpenFHE: Open-Source Fully Homomorphic Encryption Library},
  booktitle    = {WAHC@CCS},
  pages        = {53--63},
  publisher    = {{ACM}},
  year         = {2022}
}

@inproceedings{rnsckks,
  author       = {Jung Hee Cheon and
                  Kyoohyung Han and
                  Andrey Kim and
                  Miran Kim and
                  Yongsoo Song},
  title        = {A Full {RNS} Variant of Approximate Homomorphic Encryption},
  booktitle    = {{SAC}},
  series       = {Lecture Notes in Computer Science},
  volume       = {11349},
  pages        = {347--368},
  publisher    = {Springer},
  year         = {2018}
}

@inproceedings{eif,
title={Privacy-Preserving Embedding via Look-up Table Evaluation with Fully Homomorphic Encryption},
author={Jae{-}yun Kim and Saerom Park and Joohee Lee and Jung Hee Cheon},
booktitle={Forty-first International Conference on Machine Learning},
year={2024}
}

@article{kwaysorting,
  author       = {Seungwan Hong and
                  Seunghong Kim and
                  Jiheon Choi and
                  Younho Lee and
                  Jung Hee Cheon},
  title        = {Efficient Sorting of Homomorphic Encrypted Data With k-Way Sorting
                  Network},
  journal      = {{IEEE} Trans. Inf. Forensics Secur.},
  volume       = {16},
  pages        = {4389--4404},
  year         = {2021}
}

@article{tfhecounting,
  author       = {Ilia Iliashenko and
                  Malika Izabach{\`{e}}ne and
                  Axel Mertens and
                  Hilder V. L. Pereira},
  title        = {Homomorphically counting elements with the same property},
  journal      = {Proc. Priv. Enhancing Technol.},
  volume       = {2022},
  number       = {4},
  pages        = {670--683},
  year         = {2022}
}

@article{wordlevelsorting,
  author       = {Hai Huang and
                  Yongjian Wang and
                  Luyao Wang and
                  Huasheng Ge and
                  Qiang Gu},
  title        = {Secure word-level sorting based on fully homomorphic encryption},
  journal      = {J. Inf. Secur. Appl.},
  volume       = {71},
  pages        = {103372},
  year         = {2022},
  doi          = {10.1016/J.JISA.2022.103372}
}

@inproceedings{metabts,
  author       = {Youngjin Bae and
                  Jung Hee Cheon and
                  Wonhee Cho and
                  Jaehyung Kim and
                  Taekyung Kim},
  editor       = {Heng Yin and
                  Angelos Stavrou and
                  Cas Cremers and
                  Elaine Shi},
  title        = {{META-BTS:} Bootstrapping Precision Beyond the Limit},
  booktitle    = {Proceedings of the 2022 {ACM} {SIGSAC} Conference on Computer and
                  Communications Security, {CCS} 2022, Los Angeles, CA, USA, November
                  7-11, 2022},
  pages        = {223--234},
  publisher    = {{ACM}},
  year         = {2022},
  doi          = {10.1145/3548606.3560696}
}

@article{countingsortTFHE,
  author       = {Sofiane Azogagh and
                  Marc{-}Olivier Killijian and
                  F{\'{e}}lix Larose{-}Gervais},
  title        = {A non-comparison oblivious sort and its application to private k-NN},
  journal      = {{IACR} Cryptol. ePrint Arch.},
  pages        = {1894},
  year         = {2024}
}

@inproceedings{LSTMtfhe,
  author       = {Daphn{\'{e}} Trama and
                  Pierre{-}Emmanuel Clet and
                  Aymen Boudguiga and
                  Renaud Sirdey},
  editor       = {Shlomi Dolev and
                  Ehud Gudes and
                  Pascal Paillier},
  title        = {Building Blocks for {LSTM} Homomorphic Evaluation with {TFHE}},
  booktitle    = {Cyber Security, Cryptology, and Machine Learning - 7th International
                  Symposium, {CSCML} 2023, Be'er Sheva, Israel, June 29-30, 2023, Proceedings},
  series       = {Lecture Notes in Computer Science},
  volume       = {13914},
  pages        = {117--134},
  publisher    = {Springer},
  year         = {2023},
  doi          = {10.1007/978-3-031-34671-2\_9}
}

@inproceedings{bitwiseRankSort,
  author       = {Gizem S. {\c{C}}etin and
                  Yarkin Dor{\"{o}}z and
                  Berk Sunar and
                  Erkay Savas},
  editor       = {Kristin E. Lauter and
                  Francisco Rodr{\'{\i}}guez{-}Henr{\'{\i}}quez},
  title        = {Depth Optimized Efficient Homomorphic Sorting},
  booktitle    = {Progress in Cryptology - {LATINCRYPT} 2015 - 4th International Conference
                  on Cryptology and Information Security in Latin America, Guadalajara,
                  Mexico, August 23-26, 2015, Proceedings},
  series       = {Lecture Notes in Computer Science},
  volume       = {9230},
  pages        = {61--80},
  publisher    = {Springer},
  year         = {2015},
  doi          = {10.1007/978-3-319-22174-8\_4}
}

@inproceedings{LTV,
  author       = {Adriana L{\'{o}}pez{-}Alt and
                  Eran Tromer and
                  Vinod Vaikuntanathan},
  editor       = {Howard J. Karloff and
                  Toniann Pitassi},
  title        = {On-the-fly multiparty computation on the cloud via multikey fully
                  homomorphic encryption},
  booktitle    = {Proceedings of the 44th Symposium on Theory of Computing Conference,
                  {STOC} 2012, New York, NY, USA, May 19 - 22, 2012},
  pages        = {1219--1234},
  publisher    = {{ACM}},
  year         = {2012},
  doi          = {10.1145/2213977.2214086}
}

@inproceedings{TFHEkNN22,
  author       = {Yulliwas Ameur and
                  Rezak Aziz and
                  Vincent Audigier and
                  Samia Bouzefrane},
  editor       = {Josep Domingo{-}Ferrer and
                  Maryline Laurent},
  title        = {Secure and Non-interactive k-NN Classifier Using Symmetric Fully Homomorphic
                  Encryption},
  booktitle    = {Privacy in Statistical Databases - International Conference, {PSD}
                  2022, Paris, France, September 21-23, 2022, Proceedings},
  series       = {Lecture Notes in Computer Science},
  pages        = {142--154},
  publisher    = {Springer},
  year         = {2022},
  doi          = {10.1007/978-3-031-13945-1\_11}
}

@article{TFHEkNN21,
  author       = {Martin Zuber and
                  Renaud Sirdey},
  title        = {Efficient homomorphic evaluation of k-NN classifiers},
  journal      = {Proc. Priv. Enhancing Technol.},
  volume       = {2021},
  number       = {2},
  pages        = {111--129},
  year         = {2021},
  doi          = {10.2478/POPETS-2021-0020}
}

@article{BGVsort21,
  author       = {Ilia Iliashenko and
                  Vincent Zucca},
  title        = {Faster homomorphic comparison operations for {BGV} and {BFV}},
  journal      = {Proc. Priv. Enhancing Technol.},
  volume       = {2021},
  number       = {3},
  pages        = {246--264},
  year         = {2021},
  doi          = {10.2478/POPETS-2021-0046}
}

@inproceedings{TFHEkNN23,
  author       = {Kelong Cong and
                  Robin Geelen and
                  Jiayi Kang and
                  Jeongeun Park},
  editor       = {Maria Eichlseder and
                  S{\'{e}}bastien Gambs},
  title        = {Revisiting Oblivious Top-k Selection with Applications to Secure k-NN
                  Classification},
  booktitle    = {Selected Areas in Cryptography - {SAC} 2024 - 31st International Conference,
                  Montreal, QC, Canada, August 28-30, 2024, Revised Selected Papers,
                  Part {I}},
  series       = {Lecture Notes in Computer Science},
  volume       = {15516},
  pages        = {3--25},
  publisher    = {Springer},
  year         = {2024},
  doi          = {10.1007/978-3-031-82852-2\_1}
}

@inproceedings{randomforestckks,
  author       = {Hojune Shin and
                  Jina Choi and
                  Dain Lee and
                  Kyoungok Kim and
                  Younho Lee},
  editor       = {Joaqu{\'{\i}}n Garc{\'{\i}}a{-}Alfaro and
                  Rafal Kozik and
                  Michal Choras and
                  Sokratis K. Katsikas},
  title        = {Fully Homomorphic Training and Inference on Binary Decision Tree and
                  Random Forest},
  booktitle    = {Computer Security - {ESORICS} 2024 - 29th European Symposium on Research
                  in Computer Security, Bydgoszcz, Poland, September 16-20, 2024, Proceedings,
                  Part {III}},
  series       = {Lecture Notes in Computer Science},
  volume       = {14984},
  pages        = {217--237},
  publisher    = {Springer},
  year         = {2024},
  doi          = {10.1007/978-3-031-70896-1\_11}
}

@inproceedings{ckksranksort,
  author       = {Federico Mazzone and
                  Maarten H. Everts and
                  Florian Hahn and
                  Andreas Peter},
  editor       = {Lujo Bauer and
                  Giancarlo Pellegrino},
  title        = {Efficient Ranking, Order Statistics, and Sorting under {CKKS}},
  booktitle    = {34th {USENIX} Security Symposium, {USENIX} Security 2025, Seattle,
                  WA, USA, August 13-15, 2025},
  pages        = {8541--8558},
  publisher    = {{USENIX} Association},
  year         = {2025}
}

@article{implesecurity,
  author       = {Jean{-}Philippe Bossuat and
                  Rosario Cammarota and
                  Ilaria Chillotti and
                  Benjamin R. Curtis and
                  Wei Dai and
                  Huijing Gong and
                  Erin Hales and
                  Duhyeong Kim and
                  Bryan Kumara and
                  Changmin Lee and
                  Xianhui Lu and
                  Carsten Maple and
                  Alberto Pedrouzo{-}Ulloa and
                  Rachel Player and
                  Yuriy Polyakov and
                  Luis Antonio Ruiz Lopez and
                  Yongsoo Song and
                  Donggeon Yhee},
  title        = {Security Guidelines for Implementing Homomorphic Encryption},
  journal      = {{IACR} Commun. Cryptol.},
  volume       = {1},
  number       = {4},
  pages        = {26},
  year         = {2024},
  doi          = {10.62056/ANXRA69P1}
}

@inproceedings{NEXUS,
  author       = {Jiawen Zhang and
                  Xinpeng Yang and
                  Lipeng He and
                  Kejia Chen and
                  Wen{-}jie Lu and
                  Yinghao Wang and
                  Xiaoyang Hou and
                  Jian Liu and
                  Kui Ren and
                  Xiaohu Yang},
  title        = {Secure Transformer Inference Made Non-interactive},
  booktitle    = {32nd Annual Network and Distributed System Security Symposium, {NDSS}
                  2025, San Diego, California, USA, February 24-28, 2025},
  publisher    = {The Internet Society},
  year         = {2025}
}

@inproceedings{
LLMInfer,
title={Privacy-Preserving Large Language Model Inference via {GPU}-Accelerated Fully Homomorphic Encryption},
author={Leo de Castro and Antigoni Polychroniadou and Daniel Escudero},
booktitle={NeurIPS Safe Generative AI Workshop 2024},
year={2024},
}

@inproceedings{pheonix,
  title={Private and reliable neural network inference},
  author={Jovanovic, Nikola and Fischer, Marc and Steffen, Samuel and Vechev, Martin},
  booktitle={Proceedings of the 2022 ACM SIGSAC Conference on Computer and Communications Security},
  pages={1663--1677},
  year={2022}
}

@article{BFVboot,
  author       = {Robin Geelen and
                  Frederik Vercauteren},
  title        = {Bootstrapping for {BGV} and {BFV} Revisited},
  journal      = {J. Cryptol.},
  volume       = {36},
  number       = {2},
  pages        = {12},
  year         = {2023},
  doi          = {10.1007/S00145-023-09454-6}
}

@inproceedings{guo2019k,
  title={A k-Nearest Neighbor algorithm based on homomorphic encryption},
  author={Guo, Zhenzhou and Wang, Shan and Jin, Weifeng and Gong, Changqing and Lin, Na},
  booktitle={2019 IEEE International Conferences on Ubiquitous Computing \& Communications (IUCC) and Data Science and Computational Intelligence (DSCI) and Smart Computing, Networking and Services (SmartCNS)},
  pages={15--20},
  year={2019},
  organization={IEEE}
}

@article{yu2013toward,
  title={Toward secure multikeyword top-k retrieval over encrypted cloud data},
  author={Yu, Jiadi and Lu, Peng and Zhu, Yanmin and Xue, Guangtao and Li, Minglu},
  journal={IEEE transactions on dependable and secure computing},
  volume={10},
  number={4},
  pages={239--250},
  year={2013},
  publisher={IEEE}
}

@article{gu2018securing,
  title={Securing input data of deep learning inference systems via partitioned enclave execution},
  author={Gu, Zhongshu and Huang, Heqing and Zhang, Jialong and Su, Dong and Lamba, Ankita and Pendarakis, Dimitrios and Molloy, Ian},
  journal={arXiv preprint arXiv:1807.00969},
  pages={1--14},
  year={2018}
}

@inproceedings{engorgio,
  author       = {Song Bian and
                  Haowen Pan and
                  Jiaqi Hu and
                  Zhou Zhang and
                  Yunhao Fu and
                  Jiafeng Hua and
                  Yunyi Chen and
                  Bo Zhang and
                  Yier Jin and
                  Jin Dong and
                  Zhenyu Guan},
  editor       = {Lujo Bauer and
                  Giancarlo Pellegrino},
  title        = {Engorgio: An Arbitrary-Precision Unbounded-Size Hybrid Encrypted Database
                  via Quantized Fully Homomorphic Encryption},
  booktitle    = {34th {USENIX} Security Symposium, {USENIX} Security 2025, Seattle,
                  WA, USA, August 13-15, 2025},
  pages        = {8441--8460},
  publisher    = {{USENIX} Association},
  year         = {2025}
}

@misc{ckkssortingimproved,
      author = {Seunghu Kim and Eymen Ünay and Ayse Yilmazer-Metin and Hyung Tae Lee},
      title = {Optimized Rank Sort for Encrypted Real Numbers},
      howpublished = {Cryptology {ePrint} Archive, Paper 2025/1170},
      year = {2025},
}

@article{BitonicCheby,
  author       = {Lorenzo Rovida and
                  Alberto Leporati and
                  Simone Basile},
  title        = {Lightweight Sorting in Approximate Homomorphic Encryption},
  journal      = {{IACR} Cryptol. ePrint Arch.},
  pages        = {1150},
  year         = {2025}
}

@article{SIFT10k,
  author       = {David G. Lowe},
  title        = {Distinctive Image Features from Scale-Invariant Keypoints},
  journal      = {Int. J. Comput. Vis.},
  volume       = {60},
  number       = {2},
  pages        = {91--110},
  year         = {2004},
  doi          = {10.1023/B:VISI.0000029664.99615.94}
}

@article{Jegou11,
  author       = {Herv{\'{e}} J{\'{e}}gou and
                  Matthijs Douze and
                  Cordelia Schmid},
  title        = {Product Quantization for Nearest Neighbor Search},
  journal      = {{IEEE} Trans. Pattern Anal. Mach. Intell.},
  volume       = {33},
  number       = {1},
  pages        = {117--128},
  year         = {2011},
  doi          = {10.1109/TPAMI.2010.57}
}

@inproceedings{simhash,
  author       = {Moses Charikar},
  editor       = {John H. Reif},
  title        = {Similarity estimation techniques from rounding algorithms},
  booktitle    = {Proceedings on 34th Annual {ACM} Symposium on Theory of Computing,
                  May 19-21, 2002, Montr{\'{e}}al, Qu{\'{e}}bec, Canada},
  pages        = {380--388},
  publisher    = {{ACM}},
  year         = {2002},
  doi          = {10.1145/509907.509965}
}

@inproceedings{LiMicciancio2022,
  author       = {Baiyu Li and
                  Daniele Micciancio},
  editor       = {Anne Canteaut and
                  Fran{\c{c}}ois{-}Xavier Standaert},
  title        = {On the Security of Homomorphic Encryption on Approximate Numbers},
  booktitle    = {Advances in Cryptology - {EUROCRYPT} 2021 - 40th Annual International
                  Conference on the Theory and Applications of Cryptographic Techniques,
                  Zagreb, Croatia, October 17-21, 2021, Proceedings, Part {I}},
  series       = {Lecture Notes in Computer Science},
  volume       = {12696},
  pages        = {648--677},
  publisher    = {Springer},
  year         = {2021},
  doi          = {10.1007/978-3-030-77870-5\_23}
}

@article{dubey2024llama,
  title={The Llama 3 Herd of Models},
  author={Dubey, Abhimanyu and Jauhri, Abhinav and Pandey, Abhinav and Kadian, Abhishek and Al-Dahle, Ahmad and Letman, Aiesha and Mathur, Akhil and Schelten, Alan and Yang, Amy and Fan, Angela and others},
  journal={arXiv preprint arXiv:2407.21783},
  year={2024},
  url={https://arxiv.org/abs/2407.21783}
}

@article{ilyas2008survey,
  author       = {Ihab F. Ilyas and
                  George Beskales and
                  Mohamed A. Soliman},
  title        = {A survey of top-\emph{k} query processing techniques in relational
                  database systems},
  journal      = {{ACM} Comput. Surv.},
  volume       = {40},
  number       = {4},
  pages        = {11:1--11:58},
  year         = {2008},
  doi          = {10.1145/1391729.1391730}
}

@inproceedings{vaswani2017attention,
  author       = {Ashish Vaswani and
                  Noam Shazeer and
                  Niki Parmar and
                  Jakob Uszkoreit and
                  Llion Jones and
                  Aidan N. Gomez and
                  Lukasz Kaiser and
                  Illia Polosukhin},
  editor       = {Isabelle Guyon and
                  Ulrike von Luxburg and
                  Samy Bengio and
                  Hanna M. Wallach and
                  Rob Fergus and
                  S. V. N. Vishwanathan and
                  Roman Garnett},
  title        = {Attention is All you Need},
  booktitle    = {Advances in Neural Information Processing Systems 30: Annual Conference
                  on Neural Information Processing Systems 2017, December 4-9, 2017,
                  Long Beach, CA, {USA}},
  pages        = {5998--6008},
  year         = {2017}
}

@String{Computing = "Computing" }

@String{Computer = "{IEEE} Computer" }

@String{Springer = "Springer-Verlag" }

@ArtifactSoftware{R,
    title = {R: A Language and Environment for Statistical Computing},
    author = {{R Core Team}},
    organization = {R Foundation for Statistical Computing},
    address = {Vienna, Austria},
    year = {2019},
    url = {https://www.R-project.org/},
}
\appendix

\section{Open Science}\label{app:openscience}
The source code of \Privtopk is available at \url{https://github.com/yistarpro/privtopk}. It contains the implementation of \Rankselect, Merge, BootPacked, and the schedule selection on OpenFHE~\cite{openfhe}, the high-precision segmented comparison, the encrypted similarity-search pipeline of Section~\ref{exp:lsh}, and the scripts and parameter configurations used for the experiments in Section~\ref{sec:experiments}. The SIFT10K benchmark~\cite{Jegou11} is publicly available.

\section{Encoding for High-Precision Comparison}\label{app:highprec}

Since the cost of $\ESF$ grows with the domain bound $p$, high-precision inputs are handled by splitting each value into $s$ low-precision segments, one per ciphertext at a shared slot index. Comparisons are evaluated independently on each segment and combined pairwise via
\begin{equation} \label{eq:highprec}
    b_h + 4\,b_h(1 - b_h)(b_l - b_h) =
    \begin{cases}
        b_l & \text{if } b_h = 0.5,  \\
        b_h & \text{otherwise,}
    \end{cases}
\end{equation}
where $b_h, b_l \in \{0, 0.5, 1\}$ are the comparison outputs of the higher and lower segment. The factor $4b_h(1{-}b_h)$ equals $1$ if the higher segments are equal ($b_h{=}0.5$), and $0$ otherwise; therefore the lower-segment is reflected only when the higher segments do not already decide the comparison. Section~\ref{exp:highprec} instantiates this construction with the 4-bit quantization of Engorgio~\cite{engorgio} for the 16- and 32-bit evaluations. As a minor implementation difference, our version aggregates segments via a binary tree and applies the sign function to SIMD-packed pairwise comparisons, whereas Engorgio processes them sequentially and pair-by-pair.

\section{Precision and Correctness of the Pipeline}\label{app:precision}
All operations in \Privtopk other than the encrypted comparisons (\ESF and \EIF), the selection multiplication by the \EIF output, and bootstrapping are linear maps or plaintext maskings, which introduce negligible key-switching error; correctness therefore reduces to these components.

The composition parameters of the encrypted comparisons~\cite{Comparison,eif} are chosen so that (1) they tolerate bounded input noise, evaluating a noisy encoding of a value in $\Z_p$ as that exact value in the sense of $(\alpha,\epsilon)$-closeness (Definition~\ref{def:closeness}), and (2) they return their indicator with negligible output noise. Each comparison thus also suppresses the noise accumulated by the preceding operations. Meta-BTS~\cite{metabts} with two iterations is adopted for the bootstrapping method to preserve the encoded values and limit noise within the input tolerance of the subsequent comparisons. Every comparison in the pipeline therefore operates under the conditions in which the guarantees of~\cite{Comparison,eif} apply.

At our parameters, a rank computed from $u = 256$ comparisons deviates from its integer value by at most $8.6\cdot10^{-6}$, below the input tolerance $0.22$ of \EIF. Since \EIF returns its indicator with negligible output error, the selection multiplication by $\EIF$ output leaves the selected values unchanged up to the bootstrapping residual. Across all rounds, the \ESF input of the next round deviates by at most $1.0\cdot10^{-3}$ ($0.13$ in integer scale), below the tolerance $2.6\cdot10^{-3}$ ($0.33$) of the subsequent comparisons. This residual is dominated by encryption noise and decreases with a larger scaling factor.

\section{Proofs of Propositions}\label{app:proof}

\subsection{Proof of Proposition \ref{thm:esf}}\label{app:proofesf}
% \thmesf
\getkeytheorem{thmesf}

\begin{proof}

\noindent\textbf{Coincidence of $\sign$ with indicators.} 
For $x \neq y$, we have $2(x-y) \pm 1 \geq 1$ when $x > y$ and $2(x-y) \pm 1 \leq -1$ when $x < y$, so $\sign_{2p}(2(x-y)+s)$ matches both $\sI(x > y)$ and $\sI(x \geq y)$ regardless of the offset $s$. For $x = y$, the input is equal to $s$, giving $\sign_{2p}(-1) = 0 = \sI(x > y)$ and $\sign_{2p}(1) = 1 = \sI(x \geq y)$. Thus $\sign_{2p}(2(x-y) + s)$ equals $\sI(x > y)$ when $s = -1$ and $\sI(x \geq y)$ when $s = 1$.

\noindent\textbf{Transfer to $\ESF_{2p}$.} 
For $x, y \in \Z_p$, the input $2(x-y)+s$ is an odd integer in $[-2p+1, 2p-1]$, so $|2(x-y)+s| \geq 1 > \epsilon$. 
By the $(\alpha,\epsilon)$-closeness assumption, $\left| \ESF_{2p}(2(x-y)+s) - \sign_{2p}(2(x-y)+s) \right| < 2^{-\alpha}$, and since $\sign_{2p}(2(x-y)+s) = f_s(x,y)$ by the preceding case analysis, the claim follows.
\end{proof}

\subsection{Proof of Proposition \ref{thm:urankvector}}\label{app:proofofurankvector}
% \propurankvector
\getkeytheorem{propurankvector}

\begin{proof}
For each $i$, partition the indices by their value relation to $a_i$: $I_<^{(i)} = \{j : a_j < a_i\}$, $I_>^{(i)} = \{j : a_j > a_i\}$, $I_{=,0}^{(i)} = \{j : a_j = a_i, j > i\}$, and $I_{=,1}^{(i)} = \{j : a_j = a_i, j < i\}$. 

The $i$-th entry of the $\rowsum_n(\ct_B)$ evaluates to
\begin{align*}
w_i &= \sum_{j=0}^{i-1} \sI(a_j \geq a_i) + \sum_{j=i}^{n-1} \sI(a_j > a_i) \\
&= \sum_{j=0}^{n-1} \sI(a_j > a_i) + \sum_{j=0}^{i-1} \sI(a_j = a_i) = |I_>^{(i)}| + |I_{=,1}^{(i)}|.
\end{align*}

We show $w_i \neq w_j$ for any $i \neq j$ by case analysis on the values of $a_i, a_j$.

\textit{Case 1: $a_i \neq a_j$.} Without loss of generality assume $a_j < a_i$, so that $I_>^{(i)} \cup I_{=,0}^{(i)} \cup I_{=,1}^{(i)} \cup \{i\} \subseteq I_>^{(j)}$. Then
\begin{equation*}
w_i + 1 = |I_>^{(i)} \cup I_{=,1}^{(i)} \cup \{i\}| \leq |I_>^{(j)}| \leq w_j,
\end{equation*}
so $w_i < w_j$.

\textit{Case 2: $a_i = a_j$ with $i < j$.} Then $|I_>^{(i)}| = |I_>^{(j)}|$ and $I_{=,1}^{(i)} \cup \{i\} \subseteq I_{=,1}^{(j)}$, giving
\begin{equation*}
w_i + 1 = |I_>^{(i)} \cup I_{=,1}^{(i)} \cup \{i\}| \leq |I_>^{(j)} \cup I_{=,1}^{(j)}| = w_j.
\end{equation*}

In both cases, the map $i \mapsto w_i$ is injective, and $w_i < w_j$ implies $a_i \geq a_j$.
\end{proof}

\subsection{Proof of Proposition \ref{thm:thmrounds_single}}\label{app:thmrounds_single}
\getkeytheorem{thmroundS}

\begin{proof}
Let $u_i = N/n_i$ denote the sub-matrix size at round $i$. Since $n_{i+1} = n_i \cdot (k/u_i)$, we obtain $u_{i+1} = N/n_{i+1} = u_i^2/k$, or equivalently $u_{i+1}/k = (u_i/k)^2$. With base case $u_0 = u_S$, induction gives
\begin{equation}\label{eq:subsizeupdate}
    u_i = k \cdot (u_S/k)^{2^i}.
\end{equation}
The stage concludes once $n_{R_S} \leq \sqrt{N}$, equivalently $u_{R_S} =N/n_{R_S} \geq \sqrt{N}$. Substituting~\eqref{eq:subsizeupdate} and solving:
\begin{align*}
    u_{R_S} & =  k \cdot (u_S/k)^{2^{R_S}} \geq \sqrt{N} \\
    &\Leftrightarrow   2^{R_S} \cdot \log(u_S/k) \geq \log(\sqrt{N}/k) \\
    &\Leftrightarrow  R_S \geq \log\left(\frac{\log(\sqrt{N}/k)}{\log(u_S/k)}\right).
\end{align*}
Since $R_S$ is a nonnegative integer, the minimum value is the ceiling of the right-hand side, yielding the claimed expression.
\end{proof}

\subsection{Proof of Proposition \ref{thm:thmrounds_multi}}\label{app:thmrounds_multi}
% \thmroundsmulti
\getkeytheorem{thmroundsmulti}

\begin{proof}
At each round, $\BlocktopkM$ reduces the candidate count as $n_{i+1} = n_i \cdot k/u_i$. Since our strategy fixes $u_i = u_0 = u_{\text{max}}= 2^{\floor{\log \sqrt{N}}}$ at its maximal value until \textbf{M2} merging, the candidate count satisfies $n_i = n_0 \cdot (k/u_0)^i$ throughout the multi-ciphertext stage. To determine $R_M$, note that the \textbf{M2} merge is performed in the $(R_M+1)$-th round, so $\BlocktopkM$ concludes at round $R_M$; the threshold condition $n_{R_M}\cdot k/u_0 \leq \tau$ then yields:
\begin{align*}
& n_0\cdot (k/u_0)^{R_M+1} \leq   \tau\\
& \Leftrightarrow \log (n_0/\tau)  \leq {(R_M+1)}\cdot  \log (u_0/k)  \\
& \Leftrightarrow \frac{\log (n_0/\tau)}{ \log (u_0/k)} \leq R_M +1
\end{align*}
Since $R_M$ is a nonnegative integer, the ceiling gives the claimed expression.
\end{proof}

\subsection{Proof of Proposition \ref{thm:mergethres}}\label{app:mergethres}
% \mergethres
\getkeytheorem{mergethres}

\begin{proof}
Throughout, we set $u_0=u_{\max} = 2^{\lfloor\log\sqrt{N}\rfloor} \geq \sqrt{N/2}$, which holds for every power-of-two $N$, with equality when $\log_2 N$ is odd.
\noindent\textbf{Round estimation.}
If we defer \textbf{M2} merge until fewer than $u_0$ elements remain, each \Rankselect reduces the candidate count by the factor $u_0/k$. The total round count $R$ then satisfies $n_0 \cdot (k/u_0)^{R-1} \leq u_0$, giving
\begin{equation}\label{eq:roundcount}
R = \ceil{\frac{\log(n_0/k)}{\log(u_0/k)}}.
\end{equation}

\noindent\textbf{Interval where deferral is optional.}
Suppose at round $j$ we have $n_{j}$ candidates satisfying $n_{j+1} = n_{j}\cdot k/u_0 > \sqrt N$ (so a single \Rankselect does not force \textbf{M2}) and $n_{j+1} \leq N/(2k)$ (so \textbf{M2} is permitted). If we defer \textbf{M2} and instead execute $\BlocktopkM$, the next \Rankselect produces
\begin{equation}\label{eq:reduction}
n_{j+2} = n_{j+1} \cdot k/u_0 \leq \frac{N}{2k} \cdot \frac{k}{\sqrt{N/2}} = \sqrt{N/2},
\end{equation}
where we used $u_0 \geq \sqrt{N/2}$ and $n_{j+1} = n_{j} \cdot k/u_0 \leq N/(2k)$. The $n_{j+2}$ elements fit into a single matrix, so the next round can skip $\BlocktopkS$ and proceed directly to the final \Rankselect. The total round count under deferral is $j + 3$, matching~\eqref{eq:roundcount} since each round achieves the maximal reduction factor $u_0/k$. 

This also shows that, when deferral is optional, exactly two round-minimal schedules exist: \textbf{M2} at round $j+1$ followed by one $\BlocktopkS$ round ($R_S = 1$), or \textbf{M2} at round $j+2$ after one deferred $\BlocktopkM$ round ($R_S = 0$); no further deferral is possible, since $n_{j+2} \le \sqrt{N/2}$ admits no additional $\BlocktopkM$ round. The early-merge option at equal round count is therefore precisely \textbf{M2} at round $j+1$ with $R_S = 1$.

\noindent\textbf{Maximal threshold.}
Within the same candidate reduction schedule with a fixed $T_0$, $u_0$, and $R$, earlier transition to $\BlocktopkS$ is preferable, exchanging multi-$\Rankselect$ rounds for single-$\Rankselect$ rounds (Section~\ref{sec:unified_topk}). Therefore, we now derive the largest $\tau$ such that $n_{j+1} \leq \tau$ guarantees \textbf{M2} merging at round $j+1$ yields $R = j + 3$ (matching the deferred-\textbf{M2} cost). After \textbf{M2} merge, $n_{j+1} = n_{j} \cdot k/u_0$ candidates occupy a single ciphertext with sub-array size $u_{j+1} = N/n_{j+1}$. By Proposition~\ref{thm:thmrounds_single}, achieving $R_S = 1$ requires
\begin{align*}
R_S =& \ceil{\log\frac{\log(\sqrt N/k)}{\log(u_{j+1}/k)}} \leq 1 \\
\Leftrightarrow &\quad \sqrt N/k \leq (u_{j+1}/k)^2 = \left(\frac{N}{k n_{j+1}}\right)^2.
\end{align*}
Solving for $n_{j+1}$:
\begin{equation*}
n_{j+1}^2 \leq \frac{N^2}{k^2} \cdot \frac{k}{\sqrt N} = \frac{N^{3/2}}{k},
\end{equation*}
giving the threshold $\tau = \frac{N^{3/4}}{\sqrt k}$. When deferral is not optional, i.e., $n_{j+1} \leq \sqrt N$, the condition holds automatically since $\sqrt N \leq \tau$ for any $k \leq \sqrt N$, so $\tau$ serves as a generalized merge condition covering both cases.
\end{proof}

\subsection{Proof of Proposition \ref{thm:mergethres_g}}\label{app:proofmergethresg}
% \mergethresg
\getkeytheorem{mergethresg}

\begin{proof}
If $u_0$ is given with $u_0 \leq u_{\max} = 2^{\floor{\log \sqrt N}}$, the candidate-reduction trajectory of $\BlocktopkM$ under~\eqref{eq:usub} is determined independently of the merge timing, so schedules differ only in the round at which \textbf{M2} fires. Merging at round $j+1$ yields the merged count $n_{j+1}$ in a single ciphertext with sub-array size $N/n_{j+1}$, and the total round count is $R(j) = j + 2 + R_S(n_{j+1})$, where $R_S(n_{j+1})$ denotes the number of $\BlocktopkS$ rounds after the merge, given by Proposition~\ref{thm:thmrounds_single}. By the derivation of the threshold in Proposition~\ref{thm:mergethres}, $R_S(n_{j+1}) \leq 1$ if $n_{j+1} \leq \tau$, and $R_S(n_{j+1}) \geq 2$ otherwise.

Let $j^\star$ be the first round with $n_{j^\star+1} \leq \tau$. For $j > j^\star$, the following holds:
\begin{align*}
    R(j) - R(j^\star) & = (j - j^\star) + R_S(n_{j+1}) - R_S(n_{j^\star+1})\\
    &\geq (j - j^\star) - 1 \geq 0,
\end{align*}
where the first inequality uses $R_S(n_{j+1}) \geq 0$ and $R_S(n_{j^\star+1}) \leq 1$. Therefore, deferring the merge beyond $j^\star$ never decreases the round count; equality requires $j = j^\star + 1$ with $R_S(n_{j+1}) = 0$, where the single deferred round is repaid by the larger post-merge reduction.

For $j < j^\star$, we claim $R_S(n_{j+2}) \leq R_S(n_{j+1}) - 1$; that is, one round of deferral saves at least one $\BlocktopkS$ round after the merge. Suppose the merge is performed at round $j$. A single ciphertext holding the merged $n_{j+1}$ candidates has sub-array size $N/n_{j+1}$, so one $\BlocktopkS$ round reduces the count by the factor $k/(N/n_{j+1})$ to $n_{j+1}^2 k/N$ (Proposition~\ref{thm:thmrounds_single}), and counting rounds gives $R_S(n_{j+1}^2 k/N) = R_S(n_{j+1}) - 1$ whenever $R_S(n_{j+1}) \geq 1$; the condition holds since $n_{j+1} > \tau$ for every $j < j^\star$. As $R_S$ is nondecreasing, the claim reduces to showing that the deferred merged count $n_{j+2}$ is no larger than this one-round outcome $n_{j+1}^2 k/N$.

Since $j + 1 \leq j^\star$ and \textbf{M2} fires at $j^\star$, the trajectory is still multi-ciphertext at rounds $j$ and $j+1$; as $T$ is nonincreasing along the trajectory, both $T_j \geq 2$ and $T_{j+1} \geq 2$ hold. $u_{j+1}$ is updated by the rule \eqref{eq:usub}: $u_{j+1} = \min(u_j^2/k, u_{\text{max}})$. If the sub-array growth leads $u_{j+1} = u_j^2/k$:
\begin{align*}
T_j = u_j n_j/N \geq 2 &\Leftrightarrow u_j \geq 2N/n_j\\
&\Rightarrow u_{j+1} = \frac{u_j^2}{k} \geq \frac{2N}{n_j}\cdot\frac{u_j}{k} = \frac{2N}{n_{j+1}}.
\end{align*}
Otherwise, $u_{j+1} = u_{\max}$, and $T_{j+1} = u_{\max} n_{j+1}/N \geq 2$ directly gives $u_{j+1} \geq 2N/n_{j+1}$. In both cases,
\[
n_{j+2} = n_{j+1} k/u_{j+1} \leq n_{j+1}^2 k/(2N) \leq n_{j+1}^2 k/N,
\]
hence $R_S(n_{j+2}) \leq R_S(n_{j+1}^2 k/N) = R_S(n_{j+1}) - 1$ by monotonicity, proving the claim.

Applying the claim repeatedly from $j$ up to $j^\star - 1$ gives $R_S(n_{j+1}) \geq (j^\star - j) + R_S(n_{j^\star + 1})$, so $R(j) - R(j^\star) = (j - j^\star) + R_S(n_{j+1}) - R_S(n_{j^\star+1}) \geq 0$. Together with the deferral case, merging at the first round with $n_{j+1} \leq \tau$ attains the minimal total round count.
\end{proof}

\FloatBarrier

\begin{figure*}[t]
\centering
\includegraphics[width=\linewidth]{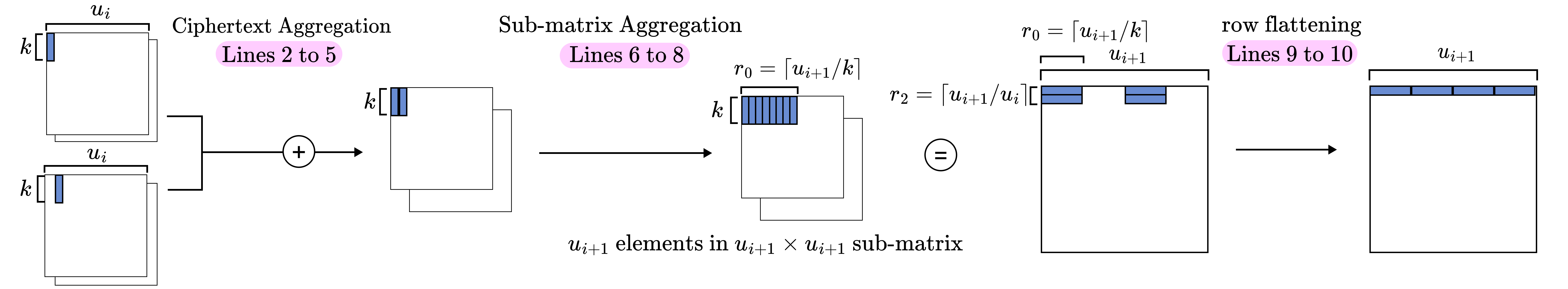}
\caption{Schematic example of the \textbf{Merge} algorithm with $L=2$ ciphertexts, with $u_{i+1}> u_{i}$. Ciphertext aggregation (lines 2--5) stacks the selected $k$-entry columns at unit offsets; sub-matrix aggregation (lines 6--8) tiles the blocks to the group width $r_0 = \lceil u_{i+1}/k \rceil$; the same slots, viewed in the $u_{i+1} \times u_{i+1}$ layout, are flattened into the first row (lines 9--10).}
\label{fig:merge}
\end{figure*}

\section{Bootstrapping with Packed Ciphertexts}\label{app:bootpacked}
Algorithm~\ref{alg:bootpacked} describes \textsf{BootPacked}. Assume we have $T$ ciphertexts each packing sub-arrays of length $u\leq \sqrt N$ with the first row of each $u \times u$ submatrix contains the values and 0 otherwise. Then each ciphertext contains only $N/u$ meaningful values among its $N$ slots. 

This sparse intermediate representation enables \textsf{BootPacked}, using the trait of CKKS bootstrapping cost being the same regardless of the slot occupancy. We aggregate multiple ciphertexts and bootstrap to amortize the bootstrapping cost. At the maximum sub-array size $u=\sqrt{N}$, one bootstrapping operation refreshes up to $\sqrt{N}$ ciphertexts simultaneously. Concretely, this reduces the number of bootstrapping operations from $T$ to $\lceil T/u\rceil$ at the cost of only $2T$ rotations and plaintext maskings; under the PrivTopk packing relation $T=nu/N$, this equals $\lceil n/N\rceil$.

\textsf{BootPacked} can be applied at any required refresh point where the candidates occupy only the first row of each submatrix, allowing the bootstrap placement to adapt to the available depth budget. Its benefit increases with the number of ciphertexts processed in parallel. For example, with $N=2^{16}$ slots and 128 ciphertexts each containing $2^{10}$ rank values, only two packed ciphertexts are bootstrapped instead of 128.

\begin{algorithm}[tb]
\caption{Bootstrapping with Packed Ciphertexts}\label{alg:bootpacked}

\begin{algorithmic}[1]
\REQUIRE Ciphertexts $\CT_{\text{in}}=\{\ct_t\}_{t=0}^{T-1}$, each holding a rank vector in the first row of every $u\times u$ sub-matrix; $u$ the sub-array length.

\ENSURE The same ciphertexts, bootstrapped and restored to their original layout.

\PROC $\textsf{BootPacked}(\CT_{\text{in}},u)$ : 

\STATE $T \leftarrow |\CT_{\text{in}}|$
\STATE $S\leftarrow  \ceil{T/u}$ \COMMENT{intermediate ciphertext count}
\FOR{$s=0$\text{ to }$S-1$}
    \STATE $t_0 \leftarrow T/S\cdot s$ 
    \STATE $\ct_{pack} \leftarrow 0$ 
    \FOR[packing ciphertexts]{$t_1=0$\text{ to }$T/S-1$}
        \STATE $ \ct_{pack} \leftarrow \ct_{pack} + \Rot(\rowmask \cdot \ct_{t_0 + t_1} ,- u\cdot t_1)$
    \ENDFOR
    \STATE $\ct_{pack}\leftarrow  \textsf{Bootstrap}(\ct_{pack})$
    \FOR[unpacking ciphertexts]{$t_1=0$\text{ to }$T/S-1$}
        \STATE $ \ct_{t_0 + t_1} \leftarrow \rowmask \cdot \Rot(\ct_{pack} ,u\cdot t_1)$
    \ENDFOR
\ENDFOR
\STATE \textbf{Return} $\{\ct_t\}_{t=0}^{T-1}$
\end{algorithmic}
\end{algorithm}

\section{Detailed Description of the \Merge Procedure}\label{app:merge}

\begin{algorithm}[tb]
\caption{Merge Algorithm}\label{alg:merge}

\begin{algorithmic}[1]
\REQUIRE Ciphertexts obtained by $\Rankselect$, $\CT_{\text{in}} = \{\ct_t\}_{t=0}^{L-1}$, Number of candidates after the preceding \Rankselect $n$, Size of each sub-array $u_{i}$, Number of top elements to retrieve $k$.

\ENSURE A single ciphertext containing $n$ elements, $\ct_{\text{out}}$, and the updated sub-array size $u_{i+1}$.

\PROC $\Merge(\CT_{\text{in}}, n, u_{i},k)$:\hfill\mbox{}

\STATE $L \leftarrow |\CT_{\text{in}}|$,\quad $u_{i+1} \leftarrow \min(N/n,\, n)$,\quad $\ct' \leftarrow 0$
\STATE $r_0 \leftarrow \ceil{u_{i+1} / k}$ 
\FOR[ciphertext aggregation]{$t = 0$ \TO $L-1$}
    \STATE $(t_0, t_1) \leftarrow (t \% r_0,\ \lfloor t/r_0 \rfloor)$
    \STATE $\ct' \leftarrow \ct' + \Rot(\ct_t,\, -(t_0 + u_{i+1}^2\cdot  t_1))$ 
\ENDFOR
\STATE $r_1 \leftarrow \ceil{\min(u_{i+1}/(kL),\, u_i/L)}$ 
\STATE $\ct' \leftarrow \rotsum(\ct',\, u_i^2 - L,\, r_1,\, 0)$
\STATE $\ct' \leftarrow \rotsum(\ct',\, u_i^2 r_1 - k u_i,\, \ceil{u_{i+1}/(k u_i)},\, 0)$\\
\COMMENT{sub-matrix aggregation}
\STATE $r_2 \leftarrow \, \lceil u_{i+1}/u_i \rceil$
\STATE $\ct_{\text{out}} \leftarrow \rowmask\cdot \rotsum(\ct',\, \max(u_i, u_{i+1}) - r_0,\, \ceil{k/r_2},\, 0)$ \\
\COMMENT{row flattening}
\STATE \textbf{Return} $\ct_{\text{out}},\ u_{i+1}$
\end{algorithmic}
\end{algorithm}

This appendix provides a detailed description of the $\Merge$ algorithm, with Algorithm~\ref{alg:merge}. Throughout, $L$ denotes the number of input ciphertexts, $u_i$ the current sub-array size, and $u_{i+1}$ the sub-array size required by the subsequent round. All quantities are powers of two, and $\rotsum$ with repetition count 1 does not perform rotation by definition. Figure~\ref{fig:merge} provides an illustrative walkthrough of the procedure for the case $u_{i+1} > u_i$.

\noindent\textbf{Initialization (Line 1).}
The next sub-array size is set as $u_{i+1}=\min(N/n,n)$, yielding $u_{i+1}=N/n$ when $n>\sqrt{N}$ and $u_{i+1}=n$ once the remaining candidates fit within a single matrix, consistent with the update rule of $\BlocktopkS$. 

\noindent\textbf{Ciphertext Aggregation (Lines 2--5).}
The $L$ input ciphertexts are rotated and accumulated into a single ciphertext. The goal of the two aggregation phases is to gather $u_{i+1}$ entries in each $u_{i+1} \times u_{i+1}$ sub-matrix. In this phase, a group of $r_0 = \lceil u_{i+1}/k \rceil$ ciphertexts supplies exactly the $u_{i+1}$ entries of one output first row, and consecutive groups are placed in consecutive output sub-matrices by the group stride $u_{i+1}^2$. If fewer than $r_0$ ciphertexts are available ($L < r_0$), the sub-matrix aggregation phase completes the collection. When $k u_i > u_{i+1}^2$, the selected entries of a single ciphertext would span multiple output sub-matrices and require an additional splitting step; the merge criterion $\tau$, together with the schedule selection of Appendix~\ref{app:schedule}, excludes this case throughout the pipeline.

\noindent\textbf{Sub-matrix Aggregation (Lines 6--8).}
If the ciphertext aggregation cannot complete the $u_{i+1}$ entries, each $u_i \times u_i$ sub-matrix holds only a block of $kL$ entries, and the two $\rotsum$ operations collect the $u_{i+1}/(kL)$ blocks that each output sub-matrix requires. The first tiles $r_1 = \lceil \min(u_{i+1}/(kL), u_i/L) \rceil$ blocks side by side, where $u_i/L$ is the largest number that fits within the $k u_i$ span occupied by one input sub-matrix. When the filled row still falls short, the second stacks $\lceil u_{i+1}/(k u_i) \rceil$ such rows, and the two counts multiply to $u_{i+1}/(kL)$, consolidating $u_{i+1}$ entries into each of the leading output sub-matrices.

\noindent\textbf{Row Flattening (Lines 9--10).}
Viewed in the $u_{i+1} \times u_{i+1}$ layout, the selected entries of each sub-matrix at this point occupy $\lceil k/r_2 \rceil$ non-empty rows, each containing $r_2 = \lceil u_{i+1}/u_i \rceil$ segments of length $r_0$. The final $\rotsum$ appends these rows end to end into the first row, producing the packing layout required by the subsequent $\Rankselect$ operation.

\noindent\textsf{Cost.} We rotate and pack $L$ ciphertexts into one ($L$ rotations and additions) and then apply three $\rotsum$ on the single ciphertext, each with $O(\log u)$ rotations and additions.

\begin{algorithm}[tb]
\caption{Initial Ciphertext Count Selection}\label{alg:countselec}

\begin{algorithmic}[1]
\REQUIRE Input array size $n$, top-$k$ value $k$, merge criterion $\tau$, parallel capacity bound $T^\star$ (a power of two).

\ENSURE Selected count $T_0^\dagger$ and sub-array size $u_0^\dagger$.

\PROC $\textsf{SelectInitialCount}(n, k, \tau, T^\star)$ :

\STATE $T_{\min} \leftarrow$ smallest power of two with $T_{\min}N/n > k$
\STATE $T_{\max} \leftarrow \max\!\left(T_{\min},\ \min(T^\star,\ u_{\max}n/N)\right)$
\STATE $R^\dagger \leftarrow \infty$, \quad $T_0^\dagger \leftarrow T_{\min}$
\FOR{$j = \log T_{\min}$ \TO $\log T_{\max}$}
    \STATE $T \leftarrow 2^{j}$
    \STATE $R \leftarrow \textsf{EstimateRounds}(n, k, \tau, T)$
    \IF[{ties resolved toward smaller $T$}]{$R < R^\dagger$}
        \STATE $R^\dagger \leftarrow R$, \quad $T_0^\dagger \leftarrow T$
    \ENDIF
\ENDFOR
\STATE $u_0^\dagger \leftarrow T_0^\dagger N/n$
\STATE \textbf{Return} $T_0^\dagger$, $u_0^\dagger$
\end{algorithmic}
\end{algorithm}

\begin{algorithm}[tb]
\caption{Round Estimation}\label{alg:estimate}

\begin{algorithmic}[1]
\REQUIRE Input array size $n$, top-$k$ value $k$, merge criterion $\tau$, initial ciphertext count $T$ with $k < TN/n \leq u_{\max}$.

\ENSURE Total number of rounds $R$

\PROC $\textsf{EstimateRounds}(n, k, \tau, T)$ :

\STATE $u \leftarrow TN/n$, \quad $R_M \leftarrow 0$, \quad $R_S \leftarrow 0$, \quad $m_2 \leftarrow 0$
\IF[{multi-ciphertext stage}]{$T > 1$}
    \WHILE{$n \cdot k/u > \tau$ \textbf{and} $T > 1$}
        \STATE $n \gets n\cdot k/u$, \quad $u \leftarrow \min(u^2/k, u_{\max})$
        \STATE $R_M\gets R_M+1$, \quad $T \gets un/N$
    \ENDWHILE
    \IF[{[M2] merge}]{$T > 1$}
        \STATE $n \gets n\cdot k/u$,\quad $T\gets 1$,\quad $m_2 \gets 1$
    \ENDIF
    \STATE $u \gets \min(N/n,\,n)$
\ENDIF
\WHILE[{single-ciphertext stage}]{$n> \sqrt{N}$}
    \STATE $n \gets n\cdot k/u$,\quad $u \gets \min(N/n,\,n)$,\quad $R_S\gets R_S+1$
\ENDWHILE
\STATE \textbf{Return} $R_M+R_S+m_2+1$ \COMMENT{final \Rankselect included}
\end{algorithmic}
\end{algorithm}

\section{Schedule Selection Procedure}\label{app:schedule}
This appendix formalizes the schedule-selection procedure described in Section~\ref{sec:reducedsubarraysize}. 
% Before any encrypted computation begins, 
$\textsf{SelectInitialCount}$ (Algorithm~\ref{alg:countselec}) enumerates the admissible initial ciphertext counts and selects $(T_0^\dagger,u_0^\dagger)$ with the minimum round count, breaking ties toward smaller $T_0$. Section~\ref{sec:reducedsubarraysize} requires the smallest $u_0$ among the minimum-round schedules, and since $u_0=T_0N/n$ increases with $T_0$, this tie-breaking rule fixes $u_0$. The valid values of $T_0$ are the powers of two in $(kn/N,\,u_{\max}n/N]$, yielding $\log \sqrt N / k$ candidates at maximum. 

The bound $T^\star$ is a deployment parameter, set once empirically from the effective parallel capacity of the execution environment. It is the largest number of ciphertexts that the environment can process in one round without a significant slowdown; beyond it, each round becomes too heavy that a reduction in the round count no longer reduces the runtime. $T^\star$ bounds the search space of $T_0$ from above, so that only an efficient range of $T_0$ is searched. However, if the lower bound $T_{\min}$ of the valid range is larger than $T^\star$, then $T^\star$ is ignored and $T_{\min}$ is used, since a further increase in the ciphertext count makes the initial round heavier and offsets any possible round reduction.

The round count of each candidate is obtained by $\textsf{EstimateRounds}$ (Algorithm~\ref{alg:estimate}), which follows the candidate-reduction recurrences of Sections~\ref{sec:topksingle} and~\ref{sec:topkmult} under the sub-array update rule~\eqref{eq:usub}, counting every round of the pipeline, including the \textbf{M2} merge and the final \Rankselect. 

\vfill

\end{document}